%% file: main.tex
\documentclass[journal]{IEEEtran}
\usepackage{amsmath,amssymb,mathtools,bm}
\usepackage{booktabs,array,multirow,tabularx}
\usepackage{graphicx}
\usepackage[T1]{fontenc}
\usepackage{algorithm}
\usepackage{algpseudocode}
\usepackage{tikz}
\usetikzlibrary{positioning,arrows.meta,fit,calc,decorations.pathreplacing}
\usepackage{cite}
\usepackage{xcolor}
\usepackage[hypertexnames=false,colorlinks=true,linkcolor=blue!50!black,citecolor=green!40!black,urlcolor=blue!50!black]{hyperref}
\newtheorem{theorem}{Theorem}
\newtheorem{lemma}{Lemma}
\newtheorem{proposition}{Proposition}
\newtheorem{corollary}{Corollary}
\newtheorem{definition}{Definition}
\newtheorem{assumption}{Assumption}
\newenvironment{proof}[1][Proof]{\begin{IEEEproof}[#1]}{\end{IEEEproof}}

\input{macros}

\begin{document}
\bstctlcite{IEEEexample:BSTcontrol}

\title{STeLLAR: Learning a Circuit Eigenbasis from Matrix--Vector Products to Serve All Matrix Powers with One Compressed Log-Spectrum}

\author{Hiroki~Hasegawa%
\thanks{This work was supported by the Japan Science and Technology Agency (JST) Support for Pioneering Research Initiated by the Next Generation (SPRING) under Grant JPMJSP2124.}%
\thanks{H. Hasegawa is with the Graduate School of Science and Technology, University of Tsukuba, Tsukuba, Japan.}%
\thanks{The code, logs and recorded outputs that reproduce all figures and tables are available from the author on request.}}

\markboth{Preprint}{Hasegawa: STeLLAR}

\maketitle

\begin{abstract}
\input{abstract}
\end{abstract}


\input{sec_intro}
\input{sec_problem}
\input{sec_negative}
\input{sec_method}
\input{sec_analysis}
\input{sec_experiments}
\input{sec_scope}
\input{sec_discussion}

\section{Conclusion}
\label{sec:conclusion}
\input{sec_conclusion}

\section*{Acknowledgment}
The author used Claude Code (Anthropic) to revise the text and proofread the English in all sections and appendices of the manuscript, including the restructuring and rewording of sentences. The author also consulted it on how to visualize the results in Figs.~1--5 and Tables~I--IV. In addition, the author asked it for advice on writing the code for the experiments in Sections~\ref{sec:num} and~\ref{sec:scope} and for the figure scripts. The author reviewed and verified all suggested text, visualizations, and code and takes full responsibility for the content of this article. The author declares no conflicts of interest.

\bibliographystyle{IEEEtran}
\bibliography{refs}

\appendices
\input{app_proofs}
\input{app_setup}

\end{document}

%% file: macros.tex
\newcommand{\R}{\mathbb{R}}
\newcommand{\E}{\mathbb{E}}
\newcommand{\diag}{\operatorname{diag}}
\newcommand{\offdiag}{\operatorname{offdiag}}
\newcommand{\Lip}{\operatorname{Lip}}
\newcommand{\dist}{\operatorname{dist}}
\newcommand{\fl}{\operatorname{fl}}
\newcommand{\nrm}[1]{\lVert #1\rVert}
\newcommand{\relF}{\mathrm{relF}}
\newcommand{\cT}{\mathcal{T}}
\newcommand{\cR}{\mathcal{R}}
\newcommand{\one}{\mathbf 1}
\newcommand{\uu}{\mathbf u}
\newcommand{\uf}[1]{^{\langle #1\rangle}}
\newcommand{\lmin}{\lambda_{\min}}
\newcommand{\lmax}{\lambda_{\max}}
\newcommand{\STL}{STeLLAR}

%% file: abstract.tex
Whitening, sampling, precision and fractional filters apply several powers $A^\beta$ of one operator $A$. A companion paper (Spectral QT) showed that, for a known structured eigenbasis of $A$, one quantized tensor train (QTT) of the log-eigenvalues serves all these powers with one error bound. Often, however, $A$ is given only by matrix--vector products, so its eigenbasis is unknown and Krylov methods pay products for every vector. In this paper, we propose STeLLAR, which learns the eigenbasis from products alone and thereby serves all real powers of $A$ with one certified representation. STeLLAR writes the eigenbasis as a positive diagonal similarity $D$, a fast transform $T$ from a dictionary and a shallow circuit $C$ of $4\times4$ orthogonal gates, and it stores the log-spectrum as one QTT $g$. All real powers $DTC\diag(e^{\beta g})C^\top T^\top D^{-1}$ therefore keep these factors and the QTT ranks of $g$. With exact eigenvectors, their per-signal errors obey the companion bound $\kappa_2(D)(e^{|\beta|\gamma}-1)$ for the log-spectral error $\gamma$. An independent sketch certifies each construction, and we prove that the application is mixed stable. Every nonzero power of a generic depth-$L$ circuit matrix has tensor-train matrix ranks $4^L$ (companion paper), whereas STeLLAR needs only $O(Ld)$ parameters ($N=2^d$). From products alone, STeLLAR detected the transform and the similarity of convection--diffusion and circulant operators up to $N=65536$ and the transform of an interface Schur complement, with relative errors of at most $1.1\times10^{-12}$. On four planted circuit matrices with costly products, one STeLLAR representation applied fourteen matrix functions with errors below $4\times10^{-13}$ and with $3.7$--$8.6$ times fewer flops per vector than a shared Lanczos basis.

%% file: sec_intro.tex
\section{Introduction}
\label{sec:intro}
\IEEEPARstart{S}{ignal} processing and scientific computing often apply several matrix functions of one operator $A$. Mahalanobis (ZCA) prewhitening applies $\Sigma^{-1/2}$ to signals with covariance $\Sigma$ \cite{kessy2018whitening}, and Gaussian sampling applies $\Sigma^{1/2}$ \cite{chow2014,pleiss2020sqrt}. Linear minimum mean-square error estimation uses the precision $\Sigma^{-1}$, Matérn-type fields have covariances $(\tau I+L)^{-\alpha}$ for several smoothness orders \cite{lindgren2011}, and spectral fractional diffusion needs $A^{-s}$ with $0<s<1$, which numerical studies compute for several orders $s$ \cite{bonito2015,harizanov2020}. The object to compute is therefore the family $\{A^\beta\}$ of real powers of one operator, applied to many vectors.

\input{fig_overview}
When $A$ has a known structured eigenbasis $V$, this family has a compact representation. Our companion paper \cite{hasegawa2026spectralqt} keeps $V$ as it is and compresses only the log-eigenvalue vector $\log\lambda$ into one quantized tensor train (QTT) $g$. All real powers $A^\beta\approx V\diag(e^{\beta g})V^{-1}$ then share the QTT ranks of $g$, and one log-spectral error bounds the per-signal error of every power. The companion also shows why the usual alternative fails as a family representation. A tensor-train (TT) approximation of each power $A^\beta$ itself needs a new representation for every exponent, because a low TT rank of $A$ does not carry over to its powers and the approximate ranks depend on the exponent, the tolerance and the accuracy criterion.

However, this representation needs the eigenbasis. Fast transforms \cite{strang1999dct}, separable factors \cite{gilboa2015structured} and estimated bases supply $V$ when the structure of $A$ is known in advance. In many computations, $A$ is available only through matrix--vector products. Interface Schur complements in domain decomposition are an example, because every product with them costs two subdomain solves \cite{chan1987ddpoisson}. Without $V$, a family must be served by Krylov methods or by a dense eigendecomposition. Krylov methods need new products for every vector \cite{saad1992,higham2008}, and for negative powers the number of products grows with the condition number \cite{druskin1998}. A dense eigendecomposition serves every function and vector, but it costs $N$ products, $O(N^3)$ operations and $N^2$ storage. Fast diagonalization \cite{lynch1964,hockney1965,buzbee1970} is the ideal reusable representation, but it requires the transform to be known.

Several lines of work approximate eigenvectors by structured factors. Learned Givens, sparse-factor and butterfly transforms approximate a given matrix or eigenvector matrix \cite{lemagoarou2018,frerix2019,dao2019butterfly,rusu2021,kondor2014}. In many-body physics, tensor networks and shallow circuits of local unitary gates approximately represent the eigenvectors of many-body localized Hamiltonians \cite{chandran2015,pollmann2016,wahl2017}, and finite-depth circuits approximate the full eigenbases of larger spin chains \cite{zhou2025tnvd}. Variational fast forwarding diagonalizes a short-time evolution by a circuit and obtains its powers by rescaling a diagonal \cite{cirstoiu2020}, and variational Hamiltonian diagonalization diagonalizes the generator itself \cite{commeau2020vhd}. Hierarchical matrices, sparse Cholesky factors of elliptic solution operators and other structured matrices can also be recovered from products \cite{lin2011hmat,halikias2024structured,schafer2024sparse,levitt2024linear}. These routes either need the entries or the eigenvectors of $A$, or treat one function, or compress the operator rather than its spectrum. The open question is therefore \emph{how to obtain, from products alone, a structured eigenbasis that keeps the family representation of \cite{hasegawa2026spectralqt}, with its closure under powers and its per-signal guarantee, and how to certify the result}.

We answer this question with STeLLAR (Spectral Tensorization of Log-eigenvalues with Learned Axis Rotations). Its key idea is to learn the eigenbasis as a product of three factors that products can identify. A positive diagonal similarity $D$ symmetrizes a class of nonnormal operators, a fast orthogonal transform $T$ is selected from a small dictionary, and a shallow brick-wall circuit $C$ of $4\times4$ orthogonal gates on the bits of the index corrects the eigenvectors that $T$ alone does not give. The log-spectrum is held as one QTT $g$, as in \cite{hasegawa2026spectralqt}. Every real power is then $\widehat A^\beta=DTC\diag(e^{\beta g})C^\top T^\top D^{-1}$, so the whole family shares $D$, $T$, $C$ and the QTT ranks of $g$ (Fig.~\ref{fig:overview}). A sketched variable-projection fit builds these factors from products, and an independent sketch certifies the result, with computable bounds for every power in eigen form. STeLLAR thus supplies the eigenbasis that the family representation of the companion takes as given, for operators in its class that only products expose.

STeLLAR contains fast diagonalization as the case $C=I$ with a dense spectrum. Beyond fast diagonalization, it detects $T$ and $D$ from products, so the structure need not be known in advance. Its circuits correct the eigenvectors that $T$ alone does not give. An independent sketch certifies every constructed representation and bounds every power in eigen form. We also prove that the application of the representation in floating point is mixed forward--backward stable.

The two papers answer complementary questions, and neither contains the other. The companion paper \cite{hasegawa2026spectralqt} asks what to store once an eigenbasis is available. It proves the rank results for individual powers, certifies the QTT of the log-spectrum, derives the error bounds for whitening, likelihood, sampling and Wiener filtering, treats estimated log-spectra, and validates the representation on electroencephalography and sea-surface-temperature data. The present paper asks how to obtain an eigenbasis when only products are available, and it validates the answer on operators given by products. The separable and estimated eigenbases of \cite{hasegawa2026spectralqt}, such as a dense spatial basis times a discrete cosine transform, generically lie outside the shallow-circuit class of Definition~\ref{def:stellar}. By the dimension count of Proposition~\ref{prop:depthcount}, a generic dense factor of size $n$ needs at least about $n^2/12$ gates. Conversely, the construction of this paper is one way to supply the estimated eigenbasis that \cite{hasegawa2026spectralqt} calls Case~III. We therefore cite the results of \cite{hasegawa2026spectralqt} that we use instead of repeating them. We restate only its rank theorem for circuit matrices (Theorem~\ref{thm:ttrank}), because it motivates the circuits and Appendix~\ref{app:proofs} reuses its proof.

Section~\ref{sec:problem} formulates the matrix-free family-serving problem, and Section~\ref{sec:negative} recalls from \cite{hasegawa2026spectralqt} why entrywise compression of each power fails, also when the eigenbasis is a circuit. Sections~\ref{sec:method} and~\ref{sec:analysis} give the construction and analyze its stability, cost and scope. The experiments then answer three questions. The first question (Q1) is whether a structured eigenbasis can be detected and certified from products alone. Experiment~2 (Table~\ref{tab:e01cost} and Fig.~\ref{fig:storage}(b)) and the held-out runs of Section~\ref{sec:num-cert} answer it. The second question (Q2) is whether one representation serves many powers and functions with less storage and work than per-power compression and Krylov methods. Experiment~1 (Table~\ref{tab:functions} and Fig.~\ref{fig:storage}(a)) answers it for storage, and Experiment~3 (Fig.~\ref{fig:reuse}) answers it for work. The third question (Q3) is whether the application is stable in floating point. Theorem~\ref{thm:stability} and Experiment~4 (Fig.~\ref{fig:s1}) answer it. Section~\ref{sec:scope} also tests where the construction fails (Fig.~\ref{fig:tradeoffs}), and Section~\ref{sec:discussion} discusses the answers and the limitations.

%% file: fig_overview.tex
\begin{figure*}[t]
\centering
\begin{tikzpicture}[x=0.42cm,y=0.27cm,font=\scriptsize]
\foreach \k in {1,...,6} {\draw[gray!70] (-0.6,\k) -- (21.7,\k);}
\foreach \k in {1,...,6} {\node[anchor=east,gray] at (-0.6,\k) {$i_{\the\numexpr7-\k\relax}$};}
\draw[fill=orange!25] (0.3,0.55) rectangle (1.5,6.45); \node at (0.9,3.5) {$D$};
\draw[fill=blue!15] (2,0.55) rectangle (3.4,6.45); \node at (2.7,3.5) {$T$};
\foreach \x/\o in {4/0,5.2/1,6.4/0,7.6/1} {
  \ifnum\o=1 \foreach \y in {1,3,5} {\draw[fill=green!25] (\x,\y-0.3) rectangle (\x+0.9,\y+1.3);}
  \else \foreach \y in {2,4} {\draw[fill=green!25] (\x,\y-0.3) rectangle (\x+0.9,\y+1.3);} \fi}
\node at (5.95,7.5) {$C$};
\foreach \k in {1,...,6} {\draw[fill=red!20] (9.45,\k-0.33) rectangle (10.55,\k+0.33);}
\foreach \k in {1,...,5} {\draw[red!60!black,thick] (10,\k+0.33) -- (10,\k+0.67);}
\node at (10,7.5) {$\diag(e^{\beta g})$};
\foreach \x/\o in {11.4/1,12.6/0,13.8/1,15/0} {
  \ifnum\o=1 \foreach \y in {1,3,5} {\draw[fill=green!25] (\x,\y-0.3) rectangle (\x+0.9,\y+1.3);}
  \else \foreach \y in {2,4} {\draw[fill=green!25] (\x,\y-0.3) rectangle (\x+0.9,\y+1.3);} \fi}
\node at (13.35,7.5) {$C^\top$};
\draw[fill=blue!15] (16.5,0.55) rectangle (18.1,6.45); \node at (17.3,3.5) {$T^\top$};
\draw[fill=orange!25] (18.6,0.55) rectangle (20.6,6.45); \node at (19.6,3.5) {$D^{-1}$};
\draw[decorate,decoration={brace,amplitude=3pt,mirror}] (0.3,0.1) -- (8.5,0.1) node[midway,below=3pt] {synthesis, once per function};
\draw[decorate,decoration={brace,amplitude=3pt,mirror}] (11.4,0.1) -- (20.6,0.1) node[midway,below=3pt] {analysis, shared by all functions};
\node[anchor=west,align=left,text width=5.6cm] at (22.4,3.6) {%
QTT $g$ with cores $G_1,\dots,G_d$ (red), $g\approx\log\lambda$\\[1pt]
$\times\beta$ rescales only the first core\\[1pt]
$\Rightarrow$ every $A^\beta$ keeps $D$, $T$, $C$ and the QTT ranks\\[1pt]
$\Rightarrow$ per-signal error $\le\kappa_2(D)(e^{|\beta|\gamma}-1)$\\[1pt]
\quad for exact eigenvectors\\[1pt]
storage $O(Ld+dR^2)$ for all powers};
\end{tikzpicture}\\[5pt]
\begin{tikzpicture}[node distance=3.6mm,>=Stealth,
  box/.style={draw,rounded corners=1.5pt,fill=gray!8,align=center,font=\scriptsize,minimum height=8.5mm,text width=29.5mm,inner sep=2pt}]
\node[box] (a) {input: products only\\ $X\mapsto AX$,\ \ $X\mapsto A^\top X$};
\node[box,right=of a] (b) {detect the similarity $D$\\ and the transform $T$};
\node[box,right=of b] (c) {fit the gates of $C$ and the\\ QTT $g$ on a Gaussian sketch};
\node[box,right=of c] (d) {certify $\widehat A$ on an\\ independent sketch};
\node[box,right=of d,fill=blue!8] (e) {serve $A^\beta x$ for all $\beta$\\ without new products};
\foreach \u/\v in {a/b,b/c,c/d,d/e} {\draw[->,thick] (\u) -- (\v);}
\end{tikzpicture}
\caption{Overview of STeLLAR. Top, the representation in eigen form as a tensor diagram on $d=6$ index bits $i_1,\dots,i_6$ (circuit depth $L=4$). Lines are index bits, and boxes are a positive diagonal similarity $D$, a fast transform $T$ selected from a dictionary, brick-wall circuits of $4\times4$ orthogonal gates, and a diagonal whose logarithm is one QTT $g$. Every power rescales only the first QTT core, and all functions applied to one vector share the analysis half. A vector $x$ enters on the right and passes the boxes from right to left. Changing $\beta$ alters only the red diagonal. Bottom, the construction from products (Algorithm~\ref{alg:build}).}
\label{fig:overview}
\end{figure*}
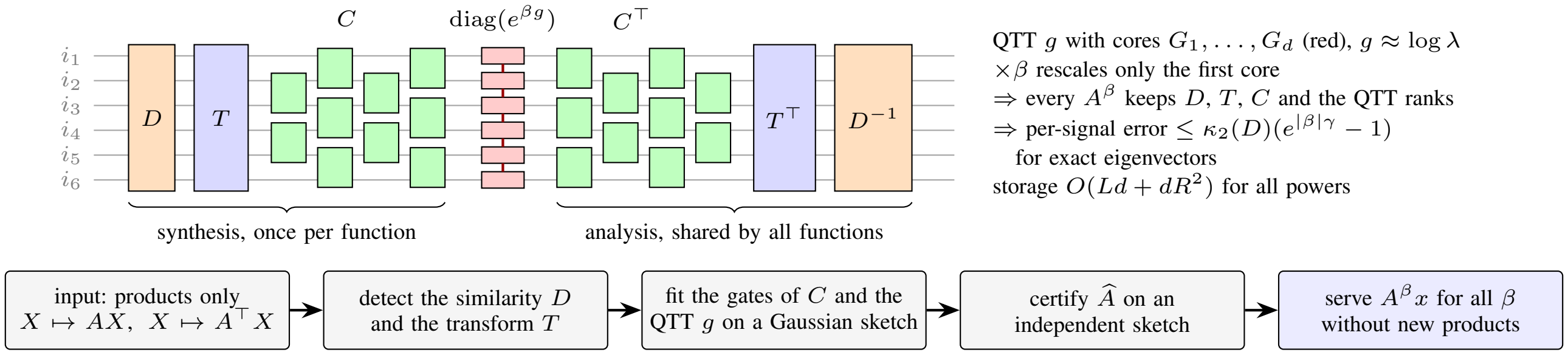

%% file: sec_problem.tex
\section{Problem Formulation}
\label{sec:problem}

\subsection{Operators given by products}
We consider operators $A\in\R^{N\times N}$, $N=2^d$, that are symmetric up to a positive diagonal similarity,
\begin{equation}
\label{eq:dsym}
\begin{gathered}A=DSD^{-1},\qquad S=S^\top,\\ D=\diag(D_{11},\dots,D_{NN})>0 .\end{gathered}
\end{equation}
This class contains symmetric operators ($D=I$), such as covariances, precisions and shifted Laplacians. It also contains nonnormal operators, such as the discretized one-dimensional convection--diffusion operator $\mathrm{tridiag}(-1-\alpha,2+c,-1+\alpha)$, which satisfies \eqref{eq:dsym} with $D=\diag(\varrho^{i})$ and $\varrho=\sqrt{(1+\alpha)/(1-\alpha)}$. For a positive diagonal $M$, $M^{1/2}AM^{-1/2}$ is symmetric if and only if $MA=A^\top M$, and $M=D^{-2}$ is unique up to scaling when the sparsity graph of $A$ is connected. If $S$ is positive definite, every function $f$ defined on the spectrum satisfies $f(A)=Df(S)D^{-1}$ \cite[Thm.~1.13]{higham2008}. In particular, the real powers are
\begin{equation}
\label{eq:powers}
\begin{gathered}A^\beta=DQ\diag(\lambda^\beta)Q^\top D^{-1},\quad\beta\in\R,\\ S=Q\diag(\lambda)Q^\top,\end{gathered}
\end{equation}
with an orthogonal $Q$, so that $V=DQ$ is an eigenbasis of $A$ with $\kappa_2(V)=\kappa_2(D)$. We assume that $A$ is available only through the products $X\mapsto AX$ and $X\mapsto A^\top X$ for blocks $X$ of vectors. Neither $Q$ nor $D$ is given.

\subsection{Notation, QTT format and circuits}
\label{sec:notation}
Here $\nrm\cdot$ is the Frobenius norm (the Euclidean norm for vectors), $\nrm\cdot_2$ the spectral norm, $\kappa_2(X)=\nrm X_2\nrm{X^{-1}}_2$ and $\relF(X,\widehat X)=\nrm{X-\widehat X}/\nrm X$. We write $\relF(f(A))$ for $\relF(f(A),f(\widehat A))$, and for a block of vectors the \emph{column-max error} is the largest relative error over its columns. As in \cite{hasegawa2026spectralqt}, an index $i\in\{0,\dots,N-1\}$ is identified with its bits $(i_1,\dots,i_d)$, $i_1$ most significant. A vector $x\in\R^N$ is a QTT if $x_i=G_1[i_1]G_2[i_2]\cdots G_d[i_d]$ with cores $G_k[i_k]\in\R^{R_{k-1}\times R_k}$ and $R_0=R_d=1$ \cite{oseledets2011tt,khoromskij2011qtt}. For $1\le q<d$, the unfolding $x\uf q\in\R^{2^q\times2^{d-q}}$ has the bits $1,\dots,q$ in its rows, and $r_q(x)=\operatorname{rank}x\uf q$ are the minimal QTT ranks. For $X\in\R^{N\times N}$, the unfolding $X\uf q\in\R^{4^q\times4^{d-q}}$ collects the row and column bits $1,\dots,q$, and $r_q(X)=\operatorname{rank}X\uf q$ are the TT-matrix ranks \cite{oseledets2010approx}. A tensor ring (TR) \cite{zhao2016tr} closes the chain by a trace, and its unfolding across $\{1,\dots,q\}$ has rank at most $r^{\rm TR}_0r^{\rm TR}_q$. The TT-matrix ranks do not change under $X\mapsto WXW^\top$ with an invertible $W=W_1\otimes W_2$, where $W_1$ acts on the bits $\le q$ and $W_2$ on the bits $>q$, and $r_q(\diag(x))=r_q(x)$.

For $u\in O(4)$ and $p\in\{1,\dots,d-1\}$, the matrix $\hat u_p=I_{2^{p-1}}\otimes u\otimes I_{2^{d-p-1}}$ is a \emph{gate} on the bits $p,p+1$. A \emph{brick-wall circuit of depth $L$} is a product $C=K_L\cdots K_1$, where the layer $K_\ell$ applies gates on all odd $p$ for odd $\ell$ and on all even $p$ for even $\ell$. The circuit has $n_C\le L\lceil(d-1)/2\rceil$ gates and is applied in $O(n_CN)$ operations. For a cut $q$, let $c_q$ be the number of layers that contain the gate on the bits $(q,q+1)$, $o_q=q\bmod2$, and $m_q=\max(2c_q-o_q,0)$ the index of the last such layer. A circuit $C$ is the identity if all its gates are.

\subsection{The matrix-free family-serving problem}
\label{sec:familyproblem}
A pipeline applies $m$ functions $f_1,\dots,f_m$ of $A$, typically real powers, to $n$ vectors $x_1,\dots,x_n$ that may arrive one at a time. Each output must meet the per-signal accuracy of \cite[Sec.~II-C]{hasegawa2026spectralqt}
\begin{equation}
\label{eq:family}
\nrm{y_{jk}-f_k(A)x_j}\le\varepsilon\nrm{f_k(A)x_j},\qquad k\le m,\ j\le n .
\end{equation}
Let $\tau_{\rm con}$ be the cost of building a representation, $c(m)$ the cost of applying all $m$ functions to one vector and $S$ the storage. The \emph{matrix-free family-serving problem} asks for a small total cost $\tau_{\rm con}+n\,c(m)$ and a small $S$ for many functions and vectors, when $A$ is given only by products and the error must be computable. It is the family-serving problem of \cite[Sec.~II-C]{hasegawa2026spectralqt} without the eigenbasis. As there, its answer depends on the \emph{representation unit}, the object that a method builds once and stores (Table~\ref{tab:methods}).

\begin{table*}[!t]
\centering\footnotesize
\caption{Representation units for $m$ functions of one operator of size $N$ applied to many vectors. Here $c_A$ is the cost of one product with $A$, $k_f$ the Krylov dimension or degree that the function $f$ needs at the target accuracy, $n_C$ the number of gates per circuit, $n_g$ the number of gates stored, $R$ the QTT rank, $T_V$ the cost of applying a known eigenbasis $V$, and $\tau_{\rm con}$ the construction cost of STeLLAR (Proposition~\ref{prop:buildcost}). All routes need in addition $O(N)$ working memory per vector.}
\label{tab:methods}
\setlength{\tabcolsep}{3.5pt}
\begin{tabularx}{\textwidth}{>{\raggedright\arraybackslash}p{3.7cm}>{\raggedright\arraybackslash}p{2.4cm}>{\raggedright\arraybackslash}p{2.6cm}>{\raggedright\arraybackslash}X>{\raggedright\arraybackslash}p{2.6cm}>{\raggedright\arraybackslash}p{2.1cm}}
\toprule
method & stored unit & setup & cost per vector, all $m$ functions & storage & needs\\
\midrule
Lanczos, one run per function \cite{saad1992,higham2008} & none & none & $\sum_fk_f(c_A+O(Nk_f))$ & $O(N\max_fk_f)$ (working) & products\\
Lanczos, one shared basis \cite{saad1992,higham2008} & none & none & $k(c_A+O(Nk))+2mNk$, $k=\max_fk_f$ & $O(Nk)$ (working) & products\\
rational and extended Krylov \cite{druskin1998,guttel2013} & factorizations & factorizations & $\sum_f(\text{solves}+\text{products})$ & sparse factors & solves\\
dense eigendecomposition & $Q$ and $\lambda$ & $N$ products, $O(N^3)$ & $2(m+1)N^2$ & $N^2$ & products\\
fast diagonalization \cite{lynch1964,hockney1965,buzbee1970} & dense $\lambda$ & $T$ known & $(m+1)\,O(N\log N)$ & $N$ & known $T$\\
TT or QTT of each $f(A)$ \cite{newtonschulz_tt,oseledets2012inv} & $m$ TT matrices & one iteration per $f$ & $\sum_f$ TT-matrix--vector products & $\sum_f$ TT ranks & low ranks of each $f(A)$\\
Spectral QT \cite{hasegawa2026spectralqt} & one QTT $g$ & $O(NR)$ & $(m+1)\,T_V+O(mN)$ & $\mathrm{par}(V)+O(dR^2)$ & known $V$\\
STeLLAR (ours) & $D$, $T$, gates, one QTT $g$ & $\tau_{\rm con}$ & $(m+1)\,O(n_CN+N\log N)$ & $O(n_g+dR^2)$ & products, structure\\
\bottomrule
\end{tabularx}
\end{table*}

The units in Table~\ref{tab:methods} trade setup against cost per vector in different ways. Krylov methods store no unit and need only products, but they pay products for every vector. Because the Lanczos basis does not depend on $f$, one run with a vector $b$ serves every function of $b$ at once, $f(S)b\approx\nrm b\,V_kf(T_k)e_1$ \cite[Chap.~13]{higham2008}, an approximation that \cite{saad1992} analyzed for the exponential. A fair comparison over $m$ functions therefore uses one shared basis of the largest needed dimension, not $m$ separate runs. A dense eigendecomposition serves every function and vector, but its setup and storage grow like $N^3$ and $N^2$. Fast diagonalization and Spectral QT serve the family at $O(N\log N)$ or $T_V$ per vector, but they need the eigenbasis in advance. A TT approximation of each $f(A)$ needs one representation per function \cite[Sec.~III]{hasegawa2026spectralqt}, and its ranks can be exponentially larger than a circuit description of the same family \cite[Suppl.\ Thm.~5]{hasegawa2026spectralqt} (Section~\ref{sec:negative}). We therefore seek a unit that, like Spectral QT, holds one compressed log-spectrum for all powers, but whose eigenbasis is learned from products and certified.

%% file: sec_negative.tex
\section{Why Entrywise Compression of Each Power Fails}
\label{sec:negative}
This section recalls why a TT or QTT approximation of each power cannot serve as the unit of the problem in Section~\ref{sec:familyproblem}. The companion paper proves this for separable eigenbases \cite[Sec.~III]{hasegawa2026spectralqt} and for circuit eigenbases, for which the gap becomes exponential in the depth \cite[Suppl.\ Thm.~5]{hasegawa2026spectralqt}. We restate the circuit case because it motivates the circuits of STeLLAR. We add a rank bound for the columns of a circuit (Lemma~\ref{lem:ent}) and a bound for tensor rings.

\subsection{Separable eigenbases}
Let $A=H_1\otimes I+I\otimes H_2$ be a positive definite Kronecker sum whose factors have distinct eigenvalues, and let $q$ be the cut between the factors. The TT-matrix rank of $A$ at this cut is at most two, but every negative power $A^\beta$ has the largest possible rank $\min(2^q,2^{d-q})$ there, and so has every tensor-ring representation in the sense $r^{\rm TR}_0r^{\rm TR}_q\ge\min(2^q,2^{d-q})$ \cite[Thm.~2]{hasegawa2026spectralqt}. At a tolerance $\varepsilon>0$, however, exponential sums give small $\varepsilon$-ranks for negative powers \cite{braess2005,grasedyck2004,hackbusch2006}. These ranks, however, depend on the exponent, on the tolerance and on whether the accuracy is required in norm or for every signal \cite[Thm.~3]{hasegawa2026spectralqt}. A TT approximation of each power therefore needs one representation per exponent, and its cost grows with the number of powers.

\subsection{Circuit eigenbases}
When the eigenbasis is a brick-wall circuit, the obstruction comes from the eigenvectors, not from the spectrum. We first bound how strongly the columns of a circuit couple the bits on the two sides of a cut.
\begin{lemma}[Schmidt ranks of circuit columns]
\label{lem:ent}
If $x=TCe_j$ with an orthogonal $T$ and a depth-$L$ brick-wall circuit $C$, then $r_q(T^\top x)\le2^{\min(m_q,q,d-q)}$ for every cut $q$.
\end{lemma}
Lemma~\ref{lem:ent} is the standard light-cone (minimal-cut) bound for local circuits (cf.~\cite{jonay2018}). A gate that does not act on the bits $(q,q+1)$ leaves the rank across $q$ unchanged, and each gate on these bits multiplies it by at most four. The same argument applied to operators gives the ranks of the powers of a circuit matrix.
\begin{theorem}[TT-matrix ranks of circuit matrices {\cite[Suppl.\ Thm.~5]{hasegawa2026spectralqt}}]
\label{thm:ttrank}
Let $C$ be a depth-$L$ brick-wall circuit with gates in $O(4)$, $\Lambda=\bigotimes_{k=1}^d\diag(\lambda_{k,0},\lambda_{k,1})$ with positive entries, and $A=C\Lambda C^\top$, so that $A^\beta=C\Lambda^\beta C^\top$ for $\beta\in\R$.
\begin{enumerate}
\item[(i)] For every cut $q$ and every $\beta$, $r_q(A^\beta)\le4^{\min\{m_q,q,d-q\}}\le4^L$.
\item[(ii)] For every $\beta$, $A^\beta=C\diag(e^{\beta g})C^\top$ with $g=\log\diag(\Lambda)$ affine in the bits, so $g$ has QTT rank at most $2$.
\item[(iii)] If $m_q\le\min(q,d-q)$, then for every $\beta\ne0$, $r_q(A^\beta)=4^{m_q}$ for almost all gates and $\lambda$. For almost all gates and $\lambda$, moreover, $r_q(A^\beta)=4^{m_q}$ for all $\beta$ outside a discrete set. If $d\ge2L$, then generically $\max_qr_q(A^\beta)=4^L$, and every TR representation of $A^\beta$ has $r^{\rm TR}_0r^{\rm TR}_L\ge4^L$.
\end{enumerate}
\end{theorem}
Theorem~\ref{thm:ttrank} separates two descriptions of the same family. For generic gates and spectra and $d\ge2L$, the TT-matrix ranks of every fixed nonzero power reach $4^L$, so a TT-matrix representation needs at least $16^L$ numbers per power, and every TR representation has $r^{\rm TR}_0r^{\rm TR}_L\ge4^L$. In contrast, the gates and the log-spectrum describe all powers at once with $6n_C+O(d)$ numbers, because each gate has six parameters in $\mathfrak{so}(4)$ and $\beta g$ keeps the rank two of $g$. The gap is one of size, not of closure, because each power is still a TT matrix of bounded rank. For special gates, such as Kronecker products of one-bit gates, the ranks stay small. The theorem also covers only powers, for which $\Lambda^\beta$ remains a Kronecker product. Theorem~\ref{thm:ttrank} restates \cite[Suppl.\ Thm.~5]{hasegawa2026spectralqt} and adds the bound for tensor rings. We restate it because it motivates the circuits, and we repeat its proof in Appendix~\ref{app:proofs} for completeness. Experiment~1 measures the gap (Fig.~\ref{fig:storage}(a)).

\subsection{Consequence for the representation unit}
\label{sec:unit}
Both results point to the same unit. If the eigenvectors are held as a transform and a circuit and the spectrum as the logarithm, every power is obtained by scaling one vector, and the family costs as much as one member. For a Kronecker sum whose factors are diagonalized by fast transforms $T_1$ and $T_2$, every power is $A^\beta=T\diag(e^{\beta\log\lambda})T^\top$ with $T=T_1\otimes T_2$, so all powers share one QTT of $\log\lambda$. The gain is closure, not a lower rank. In exact arithmetic, $\log\lambda$ generically has the ranks of $A^{-1}$ \cite[Thms.~1 and~2]{hasegawa2026spectralqt}. In floating point, its QTT rank is about the largest among the powers (Section~\ref{sec:num-acc}). On the grids of \cite[Sec.~VII]{hasegawa2026spectralqt}, likewise, a direct approximation of one non-integer power needed about the rank of the log-spectrum. The companion paper supplies this unit when the eigenbasis is known. What it leaves open, and what Section~\ref{sec:method} supplies, is a way to learn the eigenbasis from products.

%% file: sec_method.tex
\section{STeLLAR}
\label{sec:method}
Section~\ref{sec:negative} showed that the family needs an eigenbasis and one log-spectrum, not one approximation per power. As the constructive answer, this section learns the eigenbasis from products. We define the representation, derive its family-wide guarantee, and give the algorithms that apply, construct and certify it.

\subsection{Representation}
\label{sec:rep}
The eigenbasis must be identifiable from products and cheap to apply. We therefore restrict it to a product of a diagonal similarity, a fast transform and a shallow circuit, and we keep the logarithm of the spectrum as one QTT.
\begin{definition}[STeLLAR representation]
\label{def:stellar}
A STeLLAR matrix has the form
\begin{equation}
\label{eq:model}
\widehat A=D\,T\,C_U\,\diag(\omega)\,C_V^\top\,T^\top D^{-1},\qquad \omega=\zeta\odot e^{g},
\end{equation}
where
(i) $T\in\cT$ is a parameter-free orthogonal transform, namely the identity, a Kronecker product over contiguous groups of bits of orthonormal discrete sine (DST-I), cosine (DCT-II) or Hartley matrices, or a permutation of the index bits, each possibly followed by the relabeling $(0,N/2,1,N-1,\dots)$,
(ii) $C_U$ and $C_V$ are brick-wall circuits of depth $L$,
(iii) $g$ is a QTT with ranks $R_k\le R$ and $\zeta\in\{\pm1\}^N$, and
(iv) $D$ is positive diagonal with $\log D_{ii}$ affine in the bits of $i$.
It is in \emph{eigen form} if $C_U=C_V=:C$ and in \emph{SVD form} otherwise. In eigen form, \eqref{eq:model} is an eigendecomposition with eigenvalues $\omega_i$ and eigenvector matrix $V=DQ$, $Q=TC$.
\end{definition}
The three factors of the eigenbasis play different roles. The similarity $D$ extends the class beyond symmetric matrices, and because its logarithm is affine in the bits, it costs only $d$ numbers. The transform $T$ captures the global structure that a fast transform diagonalizes exactly, such as the sine eigenvectors of Dirichlet Laplacians and the Fourier eigenvectors of circulants. The circuit $C$ corrects what $T$ misses by local rotations, and $g$ compresses the log-spectrum as in \cite{hasegawa2026spectralqt}. Exactly representable, up to the QTT approximation of the log-spectrum, are Dirichlet Laplacians and their Kronecker sums (DST-I) \cite{strang1999dct}, symmetric circulants (Hartley), the convection--diffusion operators of Section~\ref{sec:problem}, and circuit matrices $C_U\Sigma C_V^\top$ with a Kronecker-product spectrum and isolated singular values, which we call \emph{spikes}. Deep circuits generate $SO(N)$, so the restriction lies in the small depth (Proposition~\ref{prop:depthcount}). Fig.~\ref{fig:overview} draws \eqref{eq:model} as a tensor diagram.

\subsection{Closure and the family-wide guarantee}
\label{sec:closure}
We next show that one representation serves the whole family. In eigen form, $\widehat A=DQ\diag(\omega)Q^\top D^{-1}$ with an orthogonal $Q$, so every function acts only on the diagonal, $f(\widehat A)=DQ\diag(f(\omega))Q^\top D^{-1}$. For powers with $\zeta=\one$, this gives
\begin{equation}
\label{eq:closure}
\begin{gathered}
\widehat A^\beta=DQ\diag\bigl(e^{\beta g}\bigr)Q^\top D^{-1},\\
\widehat A^\beta\widehat A^{\beta'}=\widehat A^{\beta+\beta'},\qquad\beta,\beta'\in\R .
\end{gathered}
\end{equation}
As in \cite[Sec.~IV-A]{hasegawa2026spectralqt}, the scaled vector $\beta g$ is again a QTT, and it shares all cores with $g$ except the first, because $(\beta g)_i=(\beta G_1[i_1])G_2[i_2]\cdots G_d[i_d]$. Every power therefore keeps $D$, $T$, $C$ and the QTT ranks, and the whole family costs as much storage as one member. The following proposition collects these facts, including the inverse in SVD form.
\begin{proposition}[closure]
\label{prop:closure}
Let $\widehat A$ be given by \eqref{eq:model}.
\begin{enumerate}
\item[(i)] $\widehat A^{-1}=D\,T\,C_V\diag(\zeta\odot e^{-g})\,C_U^\top T^\top D^{-1}$, with the same $D$, $T$, circuits and QTT ranks.
\item[(ii)] In eigen form, $f(\widehat A)=DTC\diag(f(\omega))C^\top T^\top D^{-1}$ for every $f$ defined on $\{\omega_i\}$.
\item[(iii)] In eigen form, $\widehat A^{\beta}=DTC\diag(\zeta^\beta\odot e^{\beta g})C^\top T^\top D^{-1}$ for every integer $\beta$, and for every real $\beta$ (principal power) if $\zeta=\one$. For $\beta\ne0$, $\beta g$ has the QTT ranks of $g$.
\item[(iv)] If $\lambda\in\R^N_{>0}$ and $\nrm{\log\lambda-g}_\infty\le\gamma$, then $|\lambda_i^\beta-e^{\beta g_i}|\le(e^{|\beta|\gamma}-1)\lambda_i^\beta$ for all $i$ and all real $\beta$.
\end{enumerate}
\end{proposition}
Part~(iii) with $\zeta=\one$ and part~(iv) are \cite[eqs.~(5) and~(6)]{hasegawa2026spectralqt} for the eigenbasis $V=DTC$. Neither symmetry nor normality is required, and no new fit is needed. Part~(iv) is uniform over the eigenvalues, so the small eigenvalues that dominate negative powers have the same relative accuracy as the large ones. In SVD form, $\widehat A^\beta$ is in general a STeLLAR matrix only for $\beta\in\{-1,0,1\}$, because $(U\Sigma V^\top)^{1/2}\ne U\Sigma^{1/2}V^\top$.

To pass from eigenvalues to signals, suppose first that the learned eigenvectors are exact, $Q^\top SQ=\diag(\lambda)$. With the log-spectral error $\delta=\log\lambda-g$ and $\gamma=\nrm\delta_\infty$, the error operator factors through $A^\beta$ as in \cite[eq.~(7)]{hasegawa2026spectralqt},
\begin{equation}
\label{eq:Mbeta}
A^\beta-\widehat A^\beta=DQ\diag\bigl(1-e^{-\beta\delta}\bigr)Q^\top D^{-1}A^\beta .
\end{equation}
The middle factor has eigenvalues bounded by $e^{|\beta|\gamma}-1$, and the outer factors amplify by at most $\kappa_2(D)$. Hence every signal $x$ satisfies
\begin{equation}
\label{eq:uniform}
\nrm{(A^\beta-\widehat A^\beta)x}\le\kappa_2(D)\bigl(e^{|\beta|\gamma}-1\bigr)\nrm{A^\beta x},\qquad\beta\in\R .
\end{equation}
This is the bound \cite[eq.~(8)]{hasegawa2026spectralqt} with $\kappa_2(V)=\kappa_2(D)$. It meets the per-signal criterion \eqref{eq:family} for every $|\beta|\le\beta_*$ once $\kappa_2(D)(e^{\beta_*\gamma}-1)\le\varepsilon$. For $D=I$, the whitening, likelihood, sampling and Wiener-filter bounds of \cite[Sec.~IV-C]{hasegawa2026spectralqt} also hold with the same $\delta$.

In general, the learned eigenvectors are only approximate, and the error of $\widehat A$ then has two parts. For a symmetric $H$ and $Q=TC$, the off-diagonal and the diagonal entries of $Q^\top HQ$ are orthogonal in the Frobenius inner product, so
\begin{equation}
\label{eq:defect}
\begin{split}\bigl\|H-Q\diag(e^{g})Q^\top\bigr\|^2={}&\bigl\|\offdiag(Q^\top HQ)\bigr\|^2\\&+\bigl\|\diag(Q^\top HQ)-e^{g}\bigr\|^2 .\end{split}
\end{equation}
The first term equals the sum of the energy variances of the columns of $Q$, which \cite{pollmann2016} minimize over circuits. We call its minimum over the circuits the \emph{diagonalization defect}. It is a lower bound that no QTT rank can reduce. The second term is the spectral part, which the log-spectral fit controls. The construction of Section~\ref{sec:construct} minimizes a sketch of \eqref{eq:defect}, and Section~\ref{sec:cert} certifies the total error, including the eigenvector part, for every power.

\subsection{Applying several functions}
\label{sec:apply}
In eigen form, the representation separates into three steps. The \emph{analysis} half $x\mapsto z=C^\top T^\top D^{-1}x$ does not depend on $f$, the diagonal scaling multiplies by $w_f=f(\omega)$, and the \emph{synthesis} half maps $z\mapsto DTCz$. Algorithm~\ref{alg:apply} exploits this separation. The weights of a new function are computed once from the stored log-spectrum, without products with $A$, and several functions applied to the same vectors share the analysis half.

\begin{algorithm}[t]
\caption{Applying a STeLLAR representation in eigen form to several functions}
\label{alg:apply}
\begin{algorithmic}[1]
\Require $D$, $T$, gates of $C$, QTT cores of $g$, signs $\zeta$, functions $f_1,\dots,f_m$, vectors $X\in\R^{N\times n}$
\Ensure $Y_k=f_k(\widehat A)X$ for $k=1,\dots,m$
\State expand $g$ from its QTT cores \Comment{once, $O(NR^2)$}
\State $w_k\gets\exp(\beta_kg)$ if $f_k(t)=t^{\beta_k}$ and $\zeta=\one$, $w_k\gets g$ if $f_k=\log$, else $w_k\gets f_k(\zeta\odot e^{g})$ \Comment{once per function, $O(N)$}
\State $Z\gets C^\top T^\top D^{-1}X$ \Comment{analysis, $O((n_CN+N\log N)n)$}
\For{$k=1,\dots,m$}
  \State $Y_k\gets D\,T\,C\,(w_k\odot Z)$ \Comment{synthesis, $O((n_CN+N\log N)n)$}
\EndFor
\State \Return $Y_1,\dots,Y_m$
\end{algorithmic}
\end{algorithm}

For real powers, the weights come from $\beta g$, which is again a QTT of the same ranks. This computation is the one that Theorem~\ref{thm:stability} analyzes. For other functions, $f(\omega)$ is a dense vector computed in $O(N)$ operations, and its QTT ranks are not controlled in general. Algorithm~\ref{alg:apply} expands $g$ once into a vector, as the dense cache of \cite{hasegawa2026spectralqt} does. The preserved QTT ranks therefore bear on storage and on the rank theory, not on the cost of an application. In SVD form, $x^{\pm1}$ is applied in the same way, but $\widehat A^{-1}$ exchanges the roles of $C_U$ and $C_V$, so the two do not share the analysis half.

\subsection{Construction from products}
\label{sec:construct}
The construction must find $D$, $T$, the gates and $g$ from products alone. We solve this problem by variable projection on a random sketch. Given the eigenvectors, the best diagonal follows in closed form, so only the eigenvector factors need to be optimized.

\paragraph{Sketched loss}
We draw $\Omega\in\R^{N\times k}$ with independent standard Gaussian entries ($k=32$) and form $Y=S\Omega$, where $S=D^{-1}AD$ and $D=I$ for symmetric $A$. For orthogonal $U$ and $V$ and $B=U^\top SV$, the transformed sketch is
\begin{equation}
\label{eq:sketch}
Z=U^\top Y=BW,\qquad W=V^\top\Omega .
\end{equation}
If $B$ were diagonal, each row would satisfy $Z_i=B_{ii}W_i$. The least-squares estimate of this diagonal entry and the remaining residual are
\begin{equation}
\label{eq:vp}
\delta_i=\frac{\langle Z_i,W_i\rangle}{\nrm{W_i}^2},\qquad \cR=Z-\diag(\delta)W .
\end{equation}
Here $Z_i$ and $W_i$ are the rows of $Z$ and $W$, $\delta_i$ estimates the $i$th eigenvalue, and $\cR$ collects the action of the off-diagonal entries of $B$. This elimination of the diagonal is the variable projection of \cite{golub2003}. The residual is an unbiased estimate of the defect in \eqref{eq:defect}.
\begin{proposition}[unbiased sketched loss]
\label{prop:sketch}
If $U$ and $V$ are orthogonal and independent of $\Omega$, then $\E\nrm{\cR_i}^2=(k-1)\nrm{\offdiag(B)_i}^2$ for every row $i$. Hence $\nrm{\cR}^2/(k-1)$ is an unbiased estimate of $\nrm{\offdiag(U^\top SV)}^2$, computable in $O(n_gNk)$ operations. For an orthogonal $T$, the loss of $(TC_U,TC_V)$ on $(Y,\Omega)$ equals that of $(C_U,C_V)$ on $(T^\top Y,T^\top\Omega)$, and $T^\top\Omega$ is again Gaussian.
\end{proposition}
During the fit, $U$ and $V$ adapt to $\Omega$, so the residual is only a training loss. Section~\ref{sec:cert} therefore certifies the result on an independent sketch.

\paragraph{Similarity and transform}
The similarity is detected first, because it determines $S$. We fit $\log M$, $M=D^{-2}$, affine in the bits, by Levenberg--Marquardt from products of $A$ and $A^\top$ with Gaussian probes, and we use $D$ if the relative residual of $MA-A^\top M$ on the probes is below $10^{-10}$. Otherwise $D=I$, and if $A$ is not symmetric, only the SVD form is fitted. Krylov-based balancing \cite{chen2000balancing} also finds a diagonal similarity from products, but it balances the norms only approximately by a few randomized sweeps, whereas we fit the symmetrizing similarity and check it. The transform is detected next. Each candidate $T$ (identity, and DST-I, DCT-II or Hartley on all bits or on their two halves) is scored on a separate sketch by $\chi(T)$, the estimate of $\nrm{\offdiag(T^\top ST)}/\nrm S$ from Proposition~\ref{prop:sketch} with $U=V=T$. The score $\chi(T)$ is the relative distance of $S$ to the matrices that $T$ diagonalizes, the distance that also defines the optimal circulant preconditioner \cite{chan1988optimal} and its analogues in other trigonometric algebras such as the sine, cosine and Hartley algebras \cite{dibenedetto1999}. The sine algebra is the $\tau$ algebra of \cite{bini1983}. A transform replaces the identity if $\chi(T)\le\chi(I)/2$, and it is called exact if $\chi(T)<10^{-10}$. When $\chi$ selects no transform, a look-ahead ranks the transforms by the entanglement of the leading singular vectors in each basis, and bit permutations are searched in the same way (Appendix~\ref{app:setup}). Lemma~\ref{lem:ent} justifies these scores, because in the correct basis the singular vectors of simple singular values have small Schmidt ranks.

\paragraph{Gates and log-spectrum}
Each gate is updated as $u\leftarrow u\exp(\sum_c\xi_cE_c)$, where $E_c$ is a basis of $\mathfrak{so}(4)$, by Riemannian limited-memory BFGS \cite{absil2008,huang2015broyden}. The fit starts from identity circuits if the sketched relative off-diagonal part of $T^\top ST$ is below $3\times10^{-2}$. Otherwise, block Lanczos on $S^\top S$ in the coordinates of $T$ localizes the spikes, $32$ random circuits that localize them are optimized for $400$ iterations each, and the best one is continued. The updates stay in the connected component of each gate in $O(4)$. A determinant $-1$ of a first-layer gate is equivalent to a sign change in $\zeta$, because the first layer is next to the diagonal, but beyond the first layer only gates in $SO(4)$ are reached. The log-spectrum is fitted by the TT-SVD \cite{oseledets2011tt} of $\log|\delta|$ at the smallest rank that reaches ten times the variable-projection residual, and the signs of $\delta$ give $\zeta$. The QTT is then refined together with the gates, and its rank is doubled, up to $24$, while the residual exceeds $1.5$ times the variable-projection residual. Finally, a sign pattern that is a Kronecker product of $\pm1$ vectors on the first-layer pairs is moved from $\zeta$ into the first-layer gates of $C_U$, which leaves $\widehat A$ unchanged. For the positive definite matrices SC3 of Section~\ref{sec:num-reuse}, this step removed all negative signs, so that the eigen form $C:=C_U$ has $\zeta=\one$.

\paragraph{Acceptance}
A fit is accepted if its training residual satisfies
\begin{equation}
\label{eq:accept}
\eta_{\rm tr}=\frac{\nrm{Z-\diag(\omega)W}}{k^{1/2}\nrm S}<\tau=10^{-11}.
\end{equation}
On the \emph{dense path}, $\nrm S$ is computed from the matrix. On the \emph{matrix-free path}, it is estimated from $128$ further Gaussian columns. The matrix-free path is restricted to an identity start, depth $4$ and no restarts, so its circuit stages have not been tested. The implementation fits the SVD form. For symmetric $S$, powers use the eigen form with $C:=C_U$ and $\omega:=e^g$, which presumes a positive definite $S$. The certificate of Corollary~\ref{cor:fcert} confirms this when $\min_i\omega_i>\varepsilon_{\rm up}$. Otherwise, only the SVD form is used, which gives the inverse and integer powers. Algorithm~\ref{alg:build} orders the hypotheses from cheap to expensive, and Table~\ref{tab:alg2settings} in Appendix~\ref{app:setup} lists all settings.

\begin{algorithm}[t]
\caption{Building a STeLLAR representation from products (cheap hypotheses first)}
\label{alg:build}
\begin{algorithmic}[1]
\Require products with $A$ and $A^\top$ (on the dense path also $\nrm S$ from the entries), $\tau=10^{-11}$, depths $(4,6,8)$
\Ensure $\widehat A$ with the smallest $\eta_{\rm tr}$, its certificate $\eta$, and for symmetric $S$ the eigen form with $\hat\varepsilon$
\State test symmetry, otherwise fit $D$, set $S\gets D^{-1}AD$, and select $T$ by $\chi(T)$
\State fit at depth $4$ the transform put first by the look-ahead (if any), then $T=I$ (unless $T$ is exact or $D$ was fitted), then the selected $T$, and \Return if accepted
\State if no transform, no exact $T$ and no $D$ was found, search a bit order and the orientations of the first-layer gates, and \Return if accepted
\State refit the best hypothesis other than a bit permutation at depths $4,6,8$ with restarts, and stop if accepted, after an identity start, or if $\eta_{\rm tr}$ drops by less than $10\%$
\State \Return the model with the smallest $\eta_{\rm tr}$ (accepted iff $\eta_{\rm tr}<\tau$), its certificate $\eta$ and, for symmetric $S$, the eigen form $C:=C_U$ with $\hat\varepsilon$ if $\min_i\omega_i>\varepsilon_{\rm up}$
\end{algorithmic}
\end{algorithm}

\subsection{Certification}
\label{sec:cert}
The training residual is optimistic, because $U$ and $V$ depend on $\Omega$. We therefore draw an independent Gaussian sketch $\Omega'\in\R^{N\times k'}$, $k'=32$, after fitting and selection, and compute
\begin{equation}
\label{eq:cert}
\eta=\frac{\nrm{(A-\widehat A)\Omega'}}{\nrm{A\Omega'}},\qquad \hat\varepsilon=\frac{\nrm{(S-\widehat S)\Omega'}}{\sqrt{k'}} .
\end{equation}
Here $\eta$ estimates the relative error of $\widehat A$, and $\hat\varepsilon$ estimates the absolute error of the symmetric part in eigen form. The certificate costs $k'$ products, or $2k'$ if $D\ne I$, because $\hat\varepsilon$ needs $D^{-1}A(D\Omega')$. It is reported but not used for acceptance, so an accepted fit is certified only if its $\eta$ is also small. Its reliability follows from a known property of Gaussian trace estimators.
\begin{proposition}[certificate \cite{avron2011,laurent2000}]
\label{prop:cert}
Let $\widehat A$ be independent of a Gaussian $\Omega'\in\R^{N\times k'}$ and $E=A-\widehat A$. Then $\nrm{E\Omega'}^2/k'$ is an unbiased estimator of $\nrm E^2$ with relative variance at most $2/k'$, and $\Pr[\nrm{E\Omega'}^2/k'\le(1-2\sqrt{x/k'})\nrm E^2]\le e^{-x}$ for $x>0$.
\end{proposition}
The upper tail $\Pr[\nrm{E\Omega'}^2/k'\ge(1+2\sqrt{x/k'}+2x/k')\nrm E^2]\le e^{-x}$ holds as well \cite{laurent2000}. Applying the lower tail to $E$ and the upper tail to $A$, with $k'=32$ and $x=\log20$, gives $\nrm E/\nrm A\le2.16\,\eta$ with probability at least $0.9$. In eigen form, the certificate also bounds every power.
\begin{corollary}[computable bounds for powers]
\label{cor:fcert}
Let $\widehat A$ be in eigen form with $\omega>0$, $S=D^{-1}AD$ symmetric, and $\hat\varepsilon$ as in \eqref{eq:cert}. For $0<x<k'/4$, with probability at least $1-e^{-x}$, $\nrm{S-\widehat S}\le\varepsilon_{\rm up}=\hat\varepsilon(1-2\sqrt{x/k'})^{-1/2}$. On this event, if $\min\omega>\varepsilon_{\rm up}$, then for every real $\beta$
\begin{equation}
\label{eq:fcert}
\nrm{A^\beta-\widehat A^\beta}\le\kappa_2(D)\,|\beta|\,\max_{t\in\{\min\omega-\varepsilon_{\rm up},\,\max\omega+\varepsilon_{\rm up}\}}t^{\beta-1}\,\varepsilon_{\rm up}.
\end{equation}
\end{corollary}
On the same event, $\nrm{f(A)-f(\widehat A)}\le\kappa_2(D)\Lip_J(f)\,\varepsilon_{\rm up}$ for every $f$ that is Lipschitz on $J=[\min\omega-\varepsilon_{\rm up},\max\omega+\varepsilon_{\rm up}]$ \cite{kittaneh1985}, which covers the other functions of Section~\ref{sec:num-reuse}. By Weyl's inequality, the sorted eigenvalues also satisfy $|\lambda_{(i)}-\omega_{(i)}|\le\varepsilon_{\rm up}$, so the log-spectral accuracy of Proposition~\ref{prop:closure}(iv) satisfies, after sorting,
\begin{equation}
\label{eq:gammabound}
\gamma\le-\log\Bigl(1-\frac{\varepsilon_{\rm up}}{\min\omega}\Bigr)\approx\frac{\varepsilon_{\rm up}}{\nrm S}\cdot\frac{\nrm S}{\min\omega}.
\end{equation}
The second factor in \eqref{eq:gammabound} is at least about $\kappa_2(S)$. The uniform relative accuracy is therefore certified only when $\varepsilon_{\rm up}\ll\min\omega$. The corollary presumes that $D^{-1}AD$ is exactly symmetric and that $\Omega'$ is independent of $\widehat A$.

Rounding errors in the products also limit how accurately a spectrum can be recovered. When $T$ is exact and no circuit is needed, the variable-projection estimate \eqref{eq:vp} is the diagonal estimator of \cite{bekas2007} in the transformed basis, and its accuracy is set by the products.
\begin{proposition}[spectrum from one sketch]
\label{prop:recovery}
Let $T$ be orthogonal with $T^\top ST=\diag(\lambda)$ ($C=I$), $W=T^\top\Omega$, $Z=T^\top S\Omega$ and $\delta$ as in \eqref{eq:vp}.
\begin{enumerate}
\item[(i)] In exact arithmetic, $\delta=\lambda$ for every $\Omega$ whose transformed rows $W_i$ are nonzero (almost surely for a Gaussian $\Omega$ and any $k\ge1$), and the residual vanishes.
\item[(ii)] If the products are computed as $\widehat Y=S\Omega+E_Y$ with $\nrm{E_Y}\le\varepsilon_S\nrm S_2\nrm\Omega$, the transforms satisfy $\nrm{\fl(Tz)-Tz}\le\varepsilon_T\nrm z$, and the row inner products are exact, then the computed $\hat\delta$ satisfy $|\hat\delta_i-\lambda_i|\le\nrm{F_i}/\nrm{\widehat W_i}$ with $\nrm F\le(\varepsilon_S+2\varepsilon_T+\varepsilon_S\varepsilon_T)\nrm S_2\nrm\Omega$, and their $\nrm{\widehat W_i}^2$-weighted root-mean-square error is at most $\nrm F/\nrm{\widehat W}$.
\end{enumerate}
\end{proposition}
The weighted root-mean-square error of the recovered eigenvalues is thus at most about $(\varepsilon_S+2\varepsilon_T)\nrm S_2$, the absolute accuracy that a backward-stable dense eigensolver attains. Individual eigenvalues, however, are bounded only by $\nrm F/\min_i\nrm{\widehat W_i}$, which is larger by a factor of at least $\sqrt N$. Relative to the smallest eigenvalue, $\gamma$ can therefore be no better than about $(\varepsilon_S+2\varepsilon_T)\kappa_2(S)$ for spectra recovered from products, and the bound does not control the relative accuracy of the small eigenvalues that negative powers need.

%% file: sec_analysis.tex
\section{Analysis of the Representation}
\label{sec:analysis}
The certificate bounds the error of one constructed representation. This section analyzes three further properties that decide whether the representation is useful, namely the rounding errors of its application, its cost against the units of Table~\ref{tab:methods}, and the operators that it cannot represent. The proofs are in Appendix~\ref{app:proofs}.

\subsection{Floating-point stability of the application}
\label{sec:stab}
A representation that serves many functions is applied many times, so its rounding errors must not depend strongly on the conditioning of $A$. We use the standard model $\fl(a\circ b)=(a\circ b)(1+\delta)$, $|\delta|\le\uu$, for $\circ\in\{+,-,\times,/\}$ and $\gamma_n=n\uu/(1-n\uu)$ for $n\uu<1$ \cite{higham2002}. We assume that $\fl(\exp x)=e^{x}(1+\delta)$ and, for $x>0$, $\fl(\log x)=(\log x)(1+\delta)$ with $|\delta|\le c_e\uu$ for a modest constant $c_e$. The representation is the stored data, namely the gates $\tilde u$, the QTT cores of $g$, the transform type and the slopes of $\log D$. The stored gates need not be exactly orthogonal, so we compare with the eigen-form matrix $\widehat A=DQ\diag(\omega)Q^\top D^{-1}$, $Q=TC$, built from orthogonal gates $u$ close to the stored ones.
\begin{assumption}
\label{ass:fp}
(A1) Each stored gate satisfies $\nrm{\tilde u-u}_2\le\mu$ for an orthogonal $u$ and is applied to each block of four entries by inner products of length $4$.
(A2) $T$ and $T^\top$ are applied with $\nrm{\fl(Tz)-Tz}\le\varepsilon_T\nrm z$.
(A3) The computed weights satisfy $\hat w_i=w_i(1+\theta_i)$ with $|\theta_i|\le\varepsilon_w$, where $w=f(\omega)$.
(A4) The computed diagonal of $D$ satisfies $\hat D_{ii}=D_{ii}(1+\phi_i)$ with $|\phi_i|\le\varepsilon_D$.
\end{assumption}
\begin{theorem}[mixed stability of the application]
\label{thm:stability}
Under Assumption~\ref{ass:fp}, let $\hat y$ be the result of Algorithm~\ref{alg:apply} for one function $f$ and one vector $x$, and $y=f(\widehat A)x$. Let
\begin{gather*}
\varepsilon_g=\mu+2\gamma_4(1+\mu),\qquad \varepsilon_C=(1+\varepsilon_g)^{n_C}-1,\\
\varepsilon_Q=(1+\varepsilon_T)(1+\varepsilon_C)-1,\qquad \varepsilon_1=\varepsilon_D+\uu .
\end{gather*}
Then $\hat y=f(\widehat A)(x+\Delta x)+\Delta y$ with
\begin{align*}
\nrm{\Delta x}&\le\bigl(\varepsilon_1+\kappa_2(D)\varepsilon_Q+O(\uu^2)\bigr)\nrm x,\\
\nrm{\Delta y}&\le\bigl[\kappa_2(D)(\varepsilon_w+\uu+\varepsilon_Q)+\varepsilon_1+O(\uu^2)\bigr]\\
&\qquad\times\nrm{f(\widehat A)(x+\Delta x)},
\end{align*}
and, with $\Lambda=\diag(\omega)$,
\begin{equation}
\label{eq:fwd}
\begin{split}
\nrm{\hat y-y}\le{}&\kappa_2(D)(\varepsilon_1+\varepsilon_Q)\nrm{f(\Lambda)}_2\nrm x\\
&+\bigl[\kappa_2(D)(\varepsilon_w+\uu+\varepsilon_Q)+\varepsilon_1\bigr]\nrm y+O(\uu^2).
\end{split}
\end{equation}
If the weights of $f(t)=t^\beta$ ($\zeta=\one$) are computed from the stored QTT as $\hat w_i=\fl(\exp(\beta\,\fl(g_i)))$, then (A3) holds with
\begin{equation}
\label{eq:epsw}
\varepsilon_w\le\max_i|\beta|\bigl(\gamma_{(d-1)R}\,\bar g_i+\uu|g_i|\bigr)+c_e\uu+O(\uu^2),
\end{equation}
where $\bar g_i=|G_1[i_1]|\,|G_2[i_2]|\cdots|G_d[i_d]|$ is formed from the entrywise absolute values of the cores.
\end{theorem}
Theorem~\ref{thm:stability} shows where the rounding errors come from. The constants grow linearly with the number of gates, because $\varepsilon_C\approx n_C\varepsilon_g\approx n_C(\mu+8\uu)$, with $\log_2N$ through $\varepsilon_T$, and with the QTT length $d$ and rank $R$ through \eqref{eq:epsw}. The logarithmic growth in $N$ is proved for the radix-$2$ Cooley--Tukey FFT \cite[Chap.~24]{higham2002}. For the DST-I of length $2^d$, which is computed through an FFT of length $2(N+1)$, we measure $\varepsilon_T$ instead. For nonnormal $A$, both terms of \eqref{eq:fwd} carry the factor $\kappa_2(D)$. Apart from these factors, the constants depend on the condition number of $S$ only through $\bar g\ge|g|\approx|\log\lambda|$. This quantity depends on the gauge of the QTT cores, and it can grow for rough log-spectra, but for the convection--diffusion operator CD1 we measured $\max_i\bar g_i\approx\log\kappa_2(S)$ (Section~\ref{sec:num-stab}). Because $g$ is expanded once in $O(NR^2)$ operations, expanding it in higher precision removes this dependence. For $D=I$, where no scaling is applied ($\varepsilon_1=0$), the bound reads $\nrm{\hat y-y}\le\varepsilon_Q\nrm{f(\Lambda)}_2\nrm x+(\varepsilon_w+\uu+\varepsilon_Q)\nrm y$. All quantities in it, except a measured $\varepsilon_T$, are computable from the stored data before the application. General functions that are $C^2$ near the spectrum and nonzero on it satisfy (A3) with $\operatorname{cond}_f(\omega_i)=|\omega_if'(\omega_i)/f(\omega_i)|$ in place of $|\beta|$ (Appendix~\ref{app:proofs}).

The same analysis compares the log-spectral form with a QTT of the spectrum itself. If a positive spectrum is stored as a QTT with cores $H_k$ and $\bar\lambda_i=|H_1[i_1]|\cdots|H_d[i_d]|$, and the weights are computed as $\fl(\exp(\beta\log\fl(\lambda_i)))$, then (A3) holds with
\begin{equation}
\label{eq:loglin}
\varepsilon_w^{\rm lin}\le\max_i|\beta|\Bigl(\gamma_{(d-1)R}\frac{\bar\lambda_i}{\lambda_i}+(1+c_e)\uu|\log\lambda_i|\Bigr)+c_e\uu
\end{equation}
to first order in $\gamma_{(d-1)R}\bar\lambda_i/\lambda_i$ (Corollary~\ref{cor:loglin} in Appendix~\ref{app:proofs}). The amplification $\bar\lambda_i/\lambda_i$ is large for small eigenvalues when the QTT of $\lambda$ involves cancellation, and negative powers then lose about $\log_{10}(\bar\lambda_i/\lambda_i)$ digits. In the log form, the corresponding factor $\bar g_i$ depends on $\lambda_i$ only logarithmically. If the cores of $\lambda$ are nonnegative, as for a Kronecker-product spectrum, $\bar\lambda=\lambda$, and the linear form is typically the better choice in floating point.

\subsection{Cost, storage and break-even}
\label{sec:cost}
We count floating-point operations (flops) and stored numbers. Let $c_T$ be the flop constant of the fast transform, so that it costs $c_TN\log_2N$ flops per vector, with $c_T=0$ for $T=I$ or a bit permutation.
\begin{proposition}[storage and application cost]
\label{prop:cost}
Representation \eqref{eq:model} is stored in $6n_g+2\sum_{k}R_{k-1}R_k+d$ real numbers, plus the determinant signs of the gates, the type of $T$ and the indices of the minority signs of $\zeta$. In eigen form, Algorithm~\ref{alg:apply} with $m$ functions and $n$ vectors costs
\begin{gather*}
O(NR^2)+m\,c_fN+n\bigl((m+1)\,s_1+mN\bigr),\\ s_1=(7n_C+c_T\log_2N+1)N,
\end{gather*}
flops, where $c_f$ is the cost of evaluating $f$ and $s_1$ the cost of one half. Besides the outputs, it needs $O(N(n+m))$ working memory, and it forms no $N\times N$ matrix and uses no product with $A$.
\end{proposition}
\begin{proposition}[construction cost and working memory]
\label{prop:buildcost}
One evaluation of the sketched loss and of its Riemannian gradient with respect to all gates and QTT cores costs $O(n_gNk+NR^2)$ flops, a transform score $O(Nk\log N)$ and a TT-SVD of $\log|\delta|$ $O(NR^2)$. Apart from the products and the block Krylov basis of the start, the construction needs $O(Nk)$ working memory. It uses $k$ products for the training sketch, $k'$ for the certificate ($2k'$ if $D\ne I$), $O(k)$ for the norm estimate, the transform scores and the symmetry tests, the products of the similarity fit, and up to $120(2^{\lfloor d/2\rfloor}+1)$ products for the block Krylov start.
\end{proposition}
The number of loss evaluations is bounded only by the iteration caps in Table~\ref{tab:alg2settings}. Whether the construction pays off depends on what it replaces. The next proposition gives the break-even number of vectors against any method with a setup cost and a cost per vector, and it makes this explicit for a Lanczos basis shared by all functions, the strongest product-only competitor in Table~\ref{tab:methods}.
\begin{proposition}[amortized cost and break-even]
\label{prop:amortized}
Let a method $\mathcal M$ have setup cost $\tau_{\mathcal M}$ and cost $c_{\mathcal M}(m)$ per vector for $m$ functions. STeLLAR costs $\tau_{\rm con}+\tau_w(m)+n\,c_S(m)$ with $c_S(m)=(m+1)s_1+mN$ and weight cost $\tau_w(m)=mc_fN$. If $\tau_{\mathcal M}\le\tau_{\rm con}+\tau_w(m)$, STeLLAR is cheaper for $n$ vectors if and only if $c_{\mathcal M}(m)>c_S(m)$ and
\begin{equation}
\label{eq:breakeven}
n>n^*(m)=\frac{\tau_{\rm con}+\tau_w(m)-\tau_{\mathcal M}}{c_{\mathcal M}(m)-c_S(m)} .
\end{equation}
For Lanczos with one basis of dimension $k$ shared by all functions and full reorthogonalization, $c_{\mathcal M}(m)=k\,c_A+4Nk^2+2mNk+O(Nk+mk^2)$. If $2Nk<s_1+N$, the advantage of STeLLAR per vector therefore shrinks with $m$ and vanishes for $m>(kc_A+4Nk^2-s_1)/(s_1+N-2Nk)$.
\end{proposition}
Proposition~\ref{prop:amortized} identifies where the advantage comes from. Against a shared basis, each further function costs STeLLAR one synthesis half but the basis only one product with $V_k$. The gain per vector therefore comes from the Krylov dimension $k$ of the most demanding function and from the cost $c_A$ of a product, not from the number of functions. Against a dense eigendecomposition, $\tau_{\mathcal M}=Nc_A+O(N^3)$ and $c_{\mathcal M}(m)=2(m+1)N^2$.

\subsection{What the class cannot represent}
\label{sec:class}
The representation is exact only for a structured class, and the construction can only be as accurate as the class allows. Three properties limit the class, namely the roughness of the log-spectrum, the depth of the circuit and the dimension of the set of representable matrices.

The spectral part behaves as in \cite[Sec.~IV-E]{hasegawa2026spectralqt}, whose decomposition we follow. Order the log-spectrum by the labels that the eigenvectors fix and write it as
\begin{equation}
\label{eq:logspec}
\begin{gathered}\log\lambda=c\one+\textstyle\sum_{j=1}^sh_je_{a_j}+\nu,\\ \varepsilon_\infty=\nrm\nu_\infty,\qquad \varepsilon=\nrm\nu_2/\sqrt N,\end{gathered}
\end{equation}
with a bulk level $c$, $s$ spikes of log-heights $h_j$ at distinct labels $a_j$, and a bulk roughness $\nu$. Spikes cost rank, and the roughness sets the accuracy.
\begin{proposition}[accuracy versus spikiness]
\label{prop:roughness}
\begin{enumerate}
\item[(i)] The vector $g^0=c\one+\sum_j(\log\lambda_{a_j}-c)e_{a_j}$ has $r_q(g^0)\le s+1$ for all $q$ and $\nrm{\log\lambda-g^0}_\infty\le\varepsilon_\infty$, whatever the number and heights of the spikes. With exact eigenvectors, $D=I$ and $\beta\ne0$,
\begin{gather*}
e^{-|\beta|\varepsilon_\infty}\le\frac{\relF(A^\beta)}{|\beta|\,\varepsilon_\beta}\le e^{|\beta|\varepsilon_\infty},\\ \varepsilon_\beta^2=\frac{\sum_{i\notin\{a_j\}}\lambda_i^{2\beta}\nu_i^2}{\sum_i\lambda_i^{2\beta}} .
\end{gather*}
\item[(ii)] Every $g$ with $\nrm{\log\lambda-g}_2\le\gamma\sqrt N$ has $r_q(g)\ge\rho_q-1-s$ at every cut $q$, where $\rho_q=\min\{r:\sum_{k>r}\sigma_k(\nu\uf q)^2\le N\gamma^2\}$.
\end{enumerate}
\end{proposition}
The vector $g^0$, its error bound $\varepsilon_\infty$ and part~(ii) are taken from \cite[Sec.~IV-E]{hasegawa2026spectralqt}. The two-sided estimate of $\relF(A^\beta)$ in part~(i) is new. For an independent Gaussian bulk of standard deviation $\sigma_\nu$, part~(ii) gives about $(1-\gamma^2/\sigma_\nu^2)\sqrt N/4$ ranks at the middle cut, so accuracy finer than the roughness costs $\Theta(\sqrt N)$ ranks \cite[Sec.~IV-E]{hasegawa2026spectralqt}. In contrast, every spike costs one rank and leaves the accuracy untouched.

The eigenvector part is limited by the depth. For a unit vector $x$, a cut $q$ and $r\ge1$, let $\vartheta_{q,r}(x)=(\sum_{k>r}\sigma_k(x\uf q)^2)^{1/2}$ be its distance to the vectors of Schmidt rank at most $r$ across $q$, and let $\vartheta^{(L)}(x)=\max_q\vartheta_{q,2^{\min(m_q,q,d-q)}}(T^\top x)$ be the part of $x$ outside the light cone of depth $L$.
\begin{proposition}[light-cone bound]
\label{prop:lightcone}
Let $A$ be symmetric, $C$ a depth-$L$ brick-wall circuit, $\omega\in\R^N$ arbitrary, and $\widehat A=TC\diag(\omega)C^\top T^\top$.
\begin{enumerate}
\item[(i)] If $\lambda_j$ is a simple eigenvalue of $A$ with unit eigenvector $q_j$ and gap $\Delta_j=\min_{k\ne j}|\lambda_k-\lambda_j|$, then $\nrm{A-\widehat A}_2\ge\frac{\Delta_j}{2}\,\vartheta^{(L)}(q_j)$.
\item[(ii)] If $A=\sigma^2I+\theta vv^\top$ with $\nrm v_2=1$, then $\nrm{A-\widehat A}\ge\nrm{\offdiag((TC)^\top A\,TC)}\ge|\theta|\,\vartheta^{(L)}(v)$.
\end{enumerate}
\end{proposition}
Part~(i) is a Davis--Kahan-type argument \cite{davis1970}, and part~(ii) bounds the diagonalization defect of \eqref{eq:defect}. No QTT rank makes up for missing depth. The bound is informative only for $L<d/2$, since $\vartheta^{(L)}$ vanishes once $m_q\ge\min(q,d-q)$ at every cut. For generic circuits, exactness is lost below the planted depth.
\begin{corollary}[a cliff in depth]
\label{cor:cliff}
Let $T=I$, $D=I$, $v=C^*e_a$ for a depth-$L^*$ brick-wall circuit $C^*$ with gates in $SO(4)$, $\Sigma=\sigma^2I+\theta vv^\top$ with $\theta\ne0$, $\sigma^2>0$ and $\sigma^2+\theta>0$, and $d\ge2L^*$. For $L\ge L^*$, $\Sigma$ has an exact eigen-form representation of depth $L$ whose $\log\omega$ has QTT rank at most $2$. For $L<L^*$ and gates outside a closed null set of $SO(4)^{n_C}$, every eigen-form representation with $T=I$ and depth $L$ has $\nrm{\Sigma-\widehat\Sigma}\ge|\theta|\,\vartheta^{(L)}(v)>0$ at every QTT rank.
\end{corollary}
The corollary does not control the size of the error at depth $L^*-1$, which can be small, for example when the last layer is close to the identity. If the eigenvectors are generated by a local rotation, depth instead buys accuracy continuously.
\begin{proposition}[quasi-local eigenvectors]
\label{prop:strang}
Let $K=\sum_{p=1}^{d-1}I_{2^{p-1}}\otimes k_p\otimes I_{2^{d-p-1}}$ with $k_p\in\mathfrak{so}(4)$, $\nrm{k_p}_2\le1$, $Q=e^{tK}$ and $A=Q\diag(\lambda)Q^\top$ with $\lambda>0$. The Strang splitting of $e^{tK}$ into the odd and even terms with $n$ steps is a brick-wall circuit $C_n$ of depth $L=2n+1$ with gates in $SO(4)$, and $\widehat A=C_n\diag(\lambda)C_n^\top$ satisfies
\[
\relF(A^\beta,\widehat A^\beta)\le\frac{8(d-2)|t|^3}{(L-1)^2}\qquad\text{for every real }\beta .
\]
\end{proposition}
Without such structure, an exact representation needs a depth that grows like $N^2/\log_2N$.
\begin{proposition}[dimension count]
\label{prop:depthcount}
Fix $T\in\cT$ and a circuit architecture with $\Gamma$ gates. If $6\Gamma+N<N(N+1)/2$, the symmetric matrices $TC\diag(\lambda)C^\top T^\top$, $\lambda\in\R^N$, form a Lebesgue null set of symmetric matrices. A set of symmetric matrices of positive measure therefore needs $\Gamma\ge N(N-1)/12$ gates and depth $L\ge N(N-1)/(6d)$.
\end{proposition}
These three results define the class precisely. The eigenvectors must be a dictionary transform times a shallow circuit, and the log-spectrum must have a low QTT rank at the target accuracy. One signal-processing model meets both conditions by assumption. For a spiked population covariance $\Sigma=\sigma^2I+\sum_{j=1}^s\theta_jv_jv_j^\top$ \cite{johnstone2001} whose spike directions are circuit columns, every function that is nonzero on the spectrum is again a STeLLAR matrix.
\begin{corollary}[spiked population covariances]
\label{cor:spiked}
Let $\sigma^2,\theta_j>0$ and \emph{assume} $v_j=TCe_{a_j}$ for some $T\in\cT$, brick-wall circuit $C$ and distinct labels $a_j$. Then for every $f$ with $f(\sigma^2)\ne0$ and $f(\sigma^2+\theta_j)\ne0$, $f(\Sigma)$ is a STeLLAR matrix with the same $T$ and $C$, $r_q(\log|f(\omega)|)\le s+1$ for all $q$, and $\operatorname{sign}f(\omega)$ is constant outside $\{a_j\}$. If $T=I$, then $r_q(f(\Sigma))\le1+s\,4^{\min(m_q,q,d-q)}$.
\end{corollary}
The assumption on $v_j$ is essential, because sample covariances and Haar-random spike directions are not of this form (Section~\ref{sec:scope-spiked}).

Finally, the construction itself has no convergence guarantee. Fitting the gates is a nonconvex optimization on $O(4)^{n_g}$. Convergence results for Riemannian line-search and quasi-Newton methods need assumptions that we do not verify \cite{absil2008,huang2015broyden}, and the convergence theorem of \cite{huang2015broyden} covers the full-memory Broyden class, not the limited-memory variant that we use. The search over transforms, bit orders and depths is combinatorial. Two properties are guaranteed instead. When $T$ and $D$ are exact and $C=I$, one sketch recovers the spectrum exactly in exact arithmetic (Proposition~\ref{prop:recovery}). Every constructed representation, moreover, carries the a posteriori certificate of Section~\ref{sec:cert}, independent of how it was found.

%% file: sec_experiments.tex
\section{Validation on Structured Operators}
\label{sec:num}
This section tests the claims of Sections~\ref{sec:negative}--\ref{sec:analysis} on operators with known structure. Experiment~1 compares storage and accuracy with entrywise compression, and Experiment~2 tests detection and certification from products at scale. Experiment~3 tests the reuse of one representation for many functions, and Experiment~4 tests the stability bound of Theorem~\ref{thm:stability}.

\subsection{Test operators, baselines and protocol}
\label{sec:num-setup}
Three operators are diagonalized by a fast transform. CD1 is the convection--diffusion operator $\mathrm{tridiag}(-1-\alpha,2+c,-1+\alpha)$ with $\alpha=\mathrm{Pe}/(N+1)$, P\'eclet number $\mathrm{Pe}=4$ and $c=0.02$. It is nonnormal with $\kappa_2(D)\approx54$. CD2 is a Kronecker sum $H_1\otimes I+I\otimes H_2$ of two such operators of size $2^{d/2}$ with $\kappa_2(D)=286$. CI is the symmetric circulant with $c_j=e^{-\dist(j,0)^2/(2\ell^2)}+0.05\delta_{j0}$, $\ell=N/32$, the covariance of a stationary Gaussian process on a periodic grid. Several operators have planted structure. SC$L$ is $C\Sigma C^\top$ with a random depth-$L$ circuit and a Kronecker spectrum with two spikes, F1 is $C_U\Sigma C_V^\top$ with depth-$3$ circuits, P2m, P2w and P2 have depths $4$, $5$ and $7$, P1 is F1 with permuted bits, and FC and FH are F1 in the DST-I and two-half Hartley bases. The remaining operators have no exact structure, and Section~\ref{sec:scope} uses them. Appendix~\ref{app:setup} gives all definitions.

TT and TR baselines use the TT-SVD \cite{oseledets2011tt} or TR-SVD \cite{zhao2016tr} of the dense matrix and Newton--Schulz iterations with rank truncation at ranks up to $64$, which \cite{newtonschulz_tt} analyzed for low Kronecker-rank formats and which we run in TT format. The QTT ranks of the exact $f(A)$ at a tolerance serve as a near-minimal reference for every TT method, because the TT-SVD is quasi-optimal \cite{oseledets2011tt}. Krylov baselines use products only. They are conjugate gradients and MINRES for $A^{-1}$, Lanczos with full reorthogonalization for other functions, and, in Experiment~3, one Lanczos basis shared by all functions with or without reorthogonalization. Rational baselines and extended Krylov iterations use banded solves. For every baseline, the number of poles, the degree, the Krylov dimension or the tolerance is the \emph{smallest} that reaches the target error $10^{-12}$ (column maximum on $8$ Gaussian vectors), selected with the exact reference. These choices favor the baselines. Errors are measured against dense references for $N\le2048$ and otherwise against closed forms (CD1), the FFT (CI) or the planted factors (SC3).

The thresholds of Algorithm~\ref{alg:build} were tuned on development seeds ($\ge100$) and frozen before the held-out runs. Experiments~3 and~4 and the Schur-complement test of Experiment~2 were pre-registered, with their protocols and script hashes recorded before the runs. Times are wall-clock with one BLAS thread on a shared laptop (Intel Core i7-1365U, $31.6$ GiB), and they vary by up to a factor of three between sessions. We therefore report operation counts alongside times and break-even counts as ranges.

\subsection{Experiment 1: storage and accuracy against entrywise compression}
\label{sec:num-acc}
This experiment tests whether one STeLLAR representation replaces a TT approximation of each power. For $N=1024$ (Table~\ref{tab:functions}), the QTT storage of the largest exact function among $A^{-1}$ and $A^{\pm1/2}$ is $14$ and $50$ times that of $A$ for CD1 and CD2, with ranks growing from $3$--$4$ to $19$ and $44$ at accuracy $10^{-10}$. For CI, the ranks grow only from $11$ to $14$. Newton--Schulz iterations in TT format need $15$--$58$ times the storage of $A$ for CD1 and CD2 and $3$--$5$ times for CI. In TR format, they need $123.4$ and $74.5$ KiB for CD1 and CI and reach $\relF=9.8\times10^{-11}$ and $4.5\times10^{-9}$ in $221$ and $273$~s. One STeLLAR representation of $8.9$--$19$ KiB gives all four functions with errors of at most $9.7\times10^{-14}$. Here $C=I$, and fast diagonalization with the detected $T$ and $D$ and a dense eigenvalue vector needs $8.2$ KiB and is as accurate. The QTT of the log-spectrum therefore saves storage only at larger $N$ (Experiment~2).

\begin{table}[!t]
\centering\footnotesize
\caption{Experiment 1. Rank growth, storage and accuracy of $f(A)\in\{A^{-1},A^{1/2},A^{-1/2}\}$ at $N=1024$. Ranks are the maximal QTT rank of the log-spectrum (STeLLAR) or the TT-matrix rank (QTT) for $A$ / the largest $f(A)$. KiB is for $A$ / the largest $f(A)$, where STeLLAR stores one representation for all functions, including $1.76$ KiB of identity gates. relF is the maximum over $A$ and the three functions against $Df(S)D^{-1}$. Time (s) is the construction plus four functions, or the Newton--Schulz iteration for TT.}
\label{tab:functions}
\setlength{\tabcolsep}{2.5pt}
\resizebox{\columnwidth}{!}{\input{tables/tab_functions}}
\end{table}

\begin{figure*}[!t]
\centering
\includegraphics[width=0.68\textwidth]{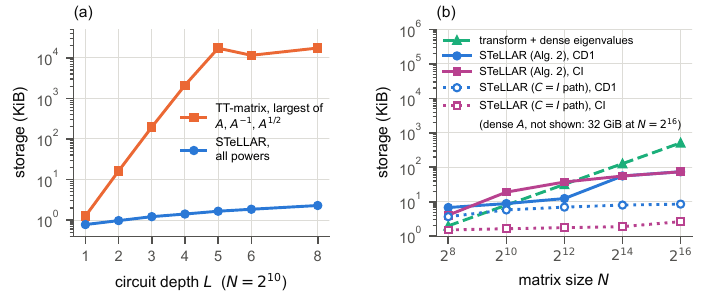}
\caption{Experiments 1 and 2, storage. (a) Depth-$L$ circuit matrices $C\Lambda C^\top$ with a Kronecker spectrum ($d=10$). The largest TT-matrix storage of $A$, $A^{-1}$ and $A^{1/2}$ at relative singular-value threshold $10^{-12}$ grows by about one order of magnitude per layer up to $L=5$, whereas STeLLAR stores the planted parameters for all powers. On this log scale, a straight rise means exponential growth in $L$. The vertical gap between the curves is the storage ratio for one power. (b) STeLLAR for CD1 and CI by Algorithm~\ref{alg:build} and by the $C=I$ path (dotted, detected $T$ and $D$, eigenvalues from one product, TT-SVD of $\log\lambda$ at tolerance $10^{-12}$), and the transform with a dense eigenvalue vector. The gates stayed at the identity except for CI at $N=65536$, so the two STeLLAR curves differ through the QTT ranks, not through circuits. Where a solid STeLLAR curve lies below the dashed curve, STeLLAR stores less than the fast diagonalization with dense eigenvalues. This holds for both operators from $N=2^{14}$. A nearly flat dotted curve means that the exact log-spectrum needs about the same QTT ranks for every $N$.}
\label{fig:storage}
\end{figure*}

Planted circuits make the gap structural, as Theorem~\ref{thm:ttrank} predicts (Fig.~\ref{fig:storage}(a)). The maximal TT-matrix ranks of $A$, $A^{-1}$ and $A^{1/2}$ are $4^L$ for $L\le3$ and $248$--$1024$ for $L\ge4$. TT-matrix storage therefore grows from $1.2$ KiB to $17$ MiB for each power, whereas STeLLAR storage grows from $0.8$ to $2.3$ KiB for all powers. For SC3 and SC4 at $N=1024$, TT with ranks up to $64$ fails ($\relF=2.9\times10^{-3}$ and $0.41$ with up to $580$ KiB), while the fitted STeLLAR representation gives $A^{\pm1}$ and $A^{\pm1/2}$ with $4.3$ KiB and errors of at most $9.1\times10^{-14}$. The exact ranks are $128$ and $256$. For SC3 this exceeds $4^3$ because of the two spikes, since each rank-one spike term adds TT-matrix rank at most $4^{m_q}$ by Lemma~\ref{lem:ent}. At $N=4096$, the exact TT-matrix ranks of SC3 are $180$--$187$, or $1.03$--$1.08$ MiB per power, against $5.4$ KiB for all powers in STeLLAR. For FC at $N=2048$, where no transform alone diagonalizes $A$, TT with ranks up to $64$ fails already for $A$ itself ($\relF=0.36$, $708$ KiB), while STeLLAR needs $4.8$ KiB with $\relF(A)=1.2\times10^{-13}$.

The log-spectral form gains closure, not a lower rank, as \cite[Sec.~VII]{hasegawa2026spectralqt} found for per-signal direct approximations on grids. At the same eigenvalue-wise relative error $10^{-12}$ for every power, the TT-SVD of the exact spectra gives $\log\lambda$ a QTT rank about as large as the largest among $\lambda$, $\lambda^{-1}$ and $\lambda^{\pm1/2}$. The ranks are $9$ against $3$--$10$ for CD1 ($N=2^{10}$ and $2^{16}$), $15$--$25$ against $3$--$26$ for CD2, and $8$ against $8$ for $\lambda^{\pm1/2}$ of CI at $N=2^{10}$, whose $\lambda$ and $\lambda^{-1}$ reached only $1.1\times10^{-12}$ and $4.6\times10^{-12}$ by the TT-SVD. One log-spectral QTT thus replaces four that are $3$--$4$ times larger in total. For CD1 and CD2, however, a rank-$3$ QTT of $\lambda$ already gives all four powers to $3\times10^{-13}$ in double precision. The log form is needed for the dynamic range of CI. At $N=2^{16}$ and accuracy $10^{-10}$, the TT-SVD of $\lambda$ and $\lambda^{-1}$ fails in double precision, while $\log\lambda$ needs rank $8$ ($3.6$ KiB).

\subsection{Experiment 2: detection and certification from products}
\label{sec:num-time}
This experiment tests whether the construction detects the structure from products alone at large $N$, and what it costs. For $N=2^8,2^{10},\dots,2^{16}$, with products only for $N\ge2^{12}$, the fitted QTT ranks of the log-spectrum are $10$--$24$ for CD1 and $7$--$24$ for CI. The storage is $6.8$--$74.5$ and $4.1$--$74.2$ KiB (Fig.~\ref{fig:storage}(b)), whereas at $N=65536$ the dense matrix needs $32$ GiB and the dense eigenvalue vector $512$ KiB. The errors of $A^\beta x$, $\beta\in\{\pm1,\pm\frac12\}$, on $8$ vectors are at most $3.2\times10^{-13}$ for CD1 and $1.1\times10^{-12}$ for CI. At $N=65536$, the relative bounds of Corollary~\ref{cor:fcert} for $\beta\in\{-1,\pm\frac12\}$ are $3.9\times10^{-12}$--$4.1\times10^{-10}$ for CD1 and $8.5\times10^{-11}$--$7.8\times10^{-10}$ for CI, each with probability at least $0.9$. The certified bounds thus often exceed the target $10^{-12}$. Measured against references, the target is reached for CD1 and narrowly missed for CI ($1.1\times10^{-12}$), and it is not reached as certified. The exact log-spectra need only ranks $9$ (CD1) and $8$ (CI). The fitted ranks up to $24$ come from the starting rank of the fit, and for CD1 at $N=65536$ they depend on the BLAS thread count ($24$ with one thread, $9$ with twelve). The constructions use $1004$ (CD1) and $232$ (CI) products, and most of the time goes to the rank-$24$ log-spectral fit ($150$ of $172$~s in one CD1 run).

\begin{table*}[!t]
\centering\footnotesize
\caption{Experiment 2, CD1 at $N=65536$ with one BLAS thread. Times are medians (s) of $5$ repetitions for a block of $8$ vectors ($3$ for the einsum extended Krylov). Setup is the STeLLAR construction, including the detection of $T$ and $D$ ($17.7$~s), or the setup of the baseline. Max err is the maximum over the $8$ columns and the computed functions. $n^*$ is the break-even number of vectors per function, ``never'' means that the baseline is not slower per vector, $^\dagger$ marks a baseline error above $10^{-12}$, and $^\ddagger$ marks overlapping timing ranges of the baseline and STeLLAR.}
\label{tab:e01cost}
\setlength{\tabcolsep}{5pt}
\input{tables/E01_cd1_cost}
\end{table*}

Table~\ref{tab:e01cost} compares STeLLAR at $N=65536$ with fast diagonalization (detected $T$ and $D$, dense $\lambda$ from one product), a Zolotarev-type rational approximation \cite{hale2008} with banded solves, Chebyshev expansions \cite{shuman2018chebyshev}, extended Krylov iterations \cite{druskin1998} and banded solves \cite{higham2002}. Per vector, STeLLAR is slower than banded solves for $A^{-1}$ and than the $12$-pole rational approximation for $A^{\pm1/2}$, and it is about as fast as fast diagonalization. Its advantages here are the storage ($74.5$ against $512$ KiB) and errors of at most $8.5\times10^{-14}$ for all four powers from one representation. Within $10^3$ vectors, the construction pays off only against Chebyshev expansions (about $5\times10^2$ vectors) and extended Krylov iterations (about $10^2$). For CI, $A^{1/2}x$ with $x\sim\mathcal N(0,I)$ is a sample of the field, and $A^{-1/2}x$ whitens it. At $N=65536$, one representation of $74.2$ KiB, built from $232$ products, gives both with errors of at most $1.1\times10^{-12}$. Circulant embedding with the FFT \cite{dietrich1997} is the classical and equally accurate method once the circulant structure is known, and STeLLAR detects the Hartley transform from products.

The interface Schur complement is a positive control of the whole pipeline on an operator that only products expose. We took the five-point Dirichlet Laplacian on two subdomains of $32$ rows each, with $N=2^8$, $2^{10}$ and $2^{12}$ interface points and seeds $0$ and $1$. Its diagonalization by the DST-I is classical in domain decomposition \cite{chan1987ddpoisson}, but neither the transform nor the matrix was supplied. The construction received only $x\mapsto Sx$, and every product cost two sparse subdomain solves. In all six runs, the DST-I was selected ($\chi=3.3$--$3.8\times10^{-16}$, against at least $7.1\times10^{-3}$ for the next candidate), the gates stayed exactly at the identity, and the fit was accepted ($\eta_{\rm tr}\le2.6\times10^{-15}$) with $232$ products including the certificate. The relative Frobenius errors of $S^{-1}$, $S^{-1/2}$ and $S^{1/2}$ on $16$ Gaussian vectors were at most $5.2\times10^{-14}$, and the bounds of Corollary~\ref{cor:fcert} at most $2.1\times10^{-12}$. A Lanczos basis shared by the three functions needed $101$--$136$ products per vector to reach $10^{-12}$ with an oracle stop, so the construction paid off after about two vectors ($1.7$--$2.3$ in products and $1.8$--$4.0$ in time). The detected transform with a dense eigenvalue vector is again equally accurate and needs only $41$ products ($73$ with a certificate) and less storage, because the log-spectral QTT reached its rank cap $24$ for $N\ge2^{10}$. The test exercises detection and certification from products, but neither the circuits nor $D$. All four pre-registered predictions held.

\subsection{Experiment 3: one representation for many functions}
\label{sec:num-reuse}
This experiment tests the main consequence of the closure, namely that one representation serves many functions without new products. We reused the four accepted SC3 representations ($N=4096$ with held-out seeds $0$--$2$ and $N=8192$ with seed $0$, $5.4$--$6.0$ KiB, built in $33$--$224$~s from $1180$--$2774$ products) for fourteen functions. They are the eight real powers $A^\beta$, $\beta\in\{-1,-\frac34,-\frac12,-\frac14,\frac14,\frac12,\frac34,2\}$, the exponentials $e^{-tA}$ for $t\in\{1,10,100\}$, $\log A$, and the resolvents $(A+\sigma I)^{-1}$ for $\sigma\in\{\lmin,0.1\}$. We also report the subsets F1 $=\{A^{-1}\}$ and F3 $=\{A^{-1},A^{\pm1/2}\}$. The baselines are one Lanczos run per function (K1), one Lanczos basis shared by all functions of a subset with full reorthogonalization (K2) or without it (K3), and the dense eigendecomposition. Every Krylov dimension is the smallest that reaches $10^{-12}$. The experiment was pre-registered with four predictions. Because the timings were noisy, a recorded deviation made products and flops the primary comparison, and the timings were repeated afterwards with an efficient Krylov evaluation (Appendix~\ref{app:setup}).

\begin{figure*}[!t]
\centering
\includegraphics[width=\textwidth]{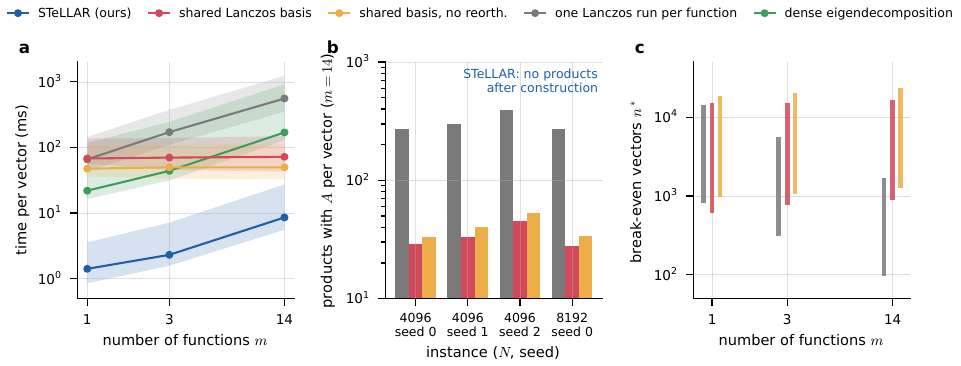}
\caption{Experiment 3, one representation for many functions (SC3, $N=4096$ with seeds $0$--$2$ and $N=8192$ with seed $0$). (a) Time per vector for $m=1$, $3$ and $14$ functions (median over $15$ interleaved rounds for each instance, line = median over the instances, band = range). STeLLAR is the fastest for every $m$, but its lead over the shared Lanczos bases, which are flat in $m$, shrinks as $m$ grows. A lower curve is faster. A curve that is flat in $m$ costs the same for any number of functions. On this log scale, the vertical gap between two curves is their speed ratio. (b) Products with $A$ per vector for all fourteen functions. Sharing one Krylov basis removes about $8/9$ of the products, and STeLLAR uses none after its construction. The saving in products matters in proportion to the cost of one product. (c) Break-even number of vectors after which the construction pays off (range over the instances and the two time scalings of Appendix~\ref{app:setup}). Many functions lower the break-even against separate runs, but not against a shared basis. If an application uses more vectors than the top of a bar, STeLLAR takes less total time than that baseline, construction included. Between the ends of a bar, the outcome depends on the instance and the time scaling.}
\label{fig:reuse}
\end{figure*}

One representation gave all fourteen functions with errors of at most $3.5\times10^{-13}$ on all four instances, without a product with $A$, and the largest errors occurred for $A^2$. Every Krylov baseline reached $10^{-12}$ for every function, and the dense eigendecomposition gave errors of at most $1.4\times10^{-14}$. Per vector, separate Lanczos runs needed $269$--$393$ products for the fourteen functions, whereas a shared basis needed $28$--$45$ with reorthogonalization and $33$--$53$ without it, about one ninth (Fig.~\ref{fig:reuse}(b)). On all instances, the most demanding function $A^{-1}$ set the dimension of the shared basis. In the flop model of Proposition~\ref{prop:amortized}, with the measured gate counts $n_C=22$--$24$, STeLLAR needs $2.3$--$2.5\times10^3N$ flops per vector for all fourteen functions. The shared basis needs $1.1$--$2.0\times10^4N$ with reorthogonalization and $0.9$--$1.4\times10^4N$ without it, so the ratios are $4.3$--$8.6$ and $3.7$--$6.1$. The experiment lies in the regime $2Nk<s_1+N$ of Proposition~\ref{prop:amortized}, so the ratio decreases with the number of functions, and the flop model predicts parity at $88$--$283$ functions. The ratio also scales with $kc_A/s_1$. Here $c_A\approx1.5\,s_1$, because a product applies the planted circuit and its transpose. For a product of $10N$ flops, the shared basis without reorthogonalization would need about as many flops as STeLLAR or fewer (ratios $0.51$--$0.86$).

The measured times agree with the flop counts in their ordering (Fig.~\ref{fig:reuse}(a)). Per vector, STeLLAR applied all fourteen functions in $5.6$--$27$~ms. It was $5.4$--$13.5$ times faster than the shared Lanczos basis ($43$--$149$~ms), $4.2$--$8.6$ times faster than the shared basis without reorthogonalization, $45$--$98$ times faster than separate Lanczos runs ($0.35$--$1.23$~s) and $18.5$--$34$ times faster than the dense eigendecomposition. Sharing the analysis half reduced the STeLLAR time for fourteen functions to $0.52$--$0.58$ of the sum of single applications at $N=8192$, against $0.54$ in the flop model. Against the shared basis, the construction paid off after $9.0\times10^2$--$1.7\times10^4$ vectors for all fourteen functions, and after $1.3\times10^3$--$2.3\times10^4$ against the shared basis without reorthogonalization (Fig.~\ref{fig:reuse}(c)). Against separate Lanczos runs, it paid off after $97$--$1.7\times10^3$ vectors for fourteen functions and $8.1\times10^2$--$1.4\times10^4$ for one. Post hoc, the eigen-form certificate on an independent sketch gave $\varepsilon_{\rm up}/\nrm{\omega}_2=1.7$--$2.1\times10^{-13}$ with probability at least $0.95$. The bounds of Corollary~\ref{cor:fcert} for $A^{-1}$ and $A^{\pm1/2}$ were $2.6$--$36$ times the true errors, so the certified bound for $A^{-1}$ ($0.83$--$3.2\times10^{-12}$) exceeds the target on three of the four instances.

Of the four pre-registered predictions, two held as registered. All errors were at most $10^{-12}$ (Q1), and the break-even against the shared basis exceeded $100$ vectors, narrowly in the registered run (Q3, at least $132$). The shared basis cost one fifth of separate runs or less in products (about $0.11$) but not in the registered timing ($0.10$--$0.26$, Q2). The predicted saving from sharing the analysis half was not confirmed in the registered timing (Q4), which noise dominated.

\subsection{Experiment 4: floating-point stability}
\label{sec:num-stab}
This experiment tests Theorem~\ref{thm:stability} and the comparison \eqref{eq:loglin} on exact representations, so that only rounding is measured. The test cases were SC-type matrices ($T=D=I$, a random depth-$3$ circuit of Haar gates in $SO(4)$, a Kronecker spectrum with two spikes and $a\in\{0.3,1,2\}$ controlling $\kappa_2(S)$) and CD1 with $c\in\{2\times10^{-2},2\times10^{-4},2\times10^{-6}\}$ ($T$ = DST-I, $D\ne I$). We used $N=2^8,2^{10},\dots,2^{16}$, $\beta\in\{-1,-\frac12,\frac12,1,2\}$ and four vectors. Single-precision runs carried out all operations in single precision and were compared with the same algorithm in double precision. Double-precision runs ($N\le2^{10}$) were compared with $34$-digit references. We evaluated \eqref{eq:fwd} with the measured gate error $\mu$, the measured transform error $\varepsilon_T$, $c_e=4$, and $\gamma_{(d-1)R+d}$ in \eqref{eq:epsw} to include the rounding of the stored cores. Because no published bound covers the mixed-radix FFT used, the CD1 bounds are semi-empirical.

\begin{figure*}[!t]
\centering
\includegraphics[width=0.86\textwidth]{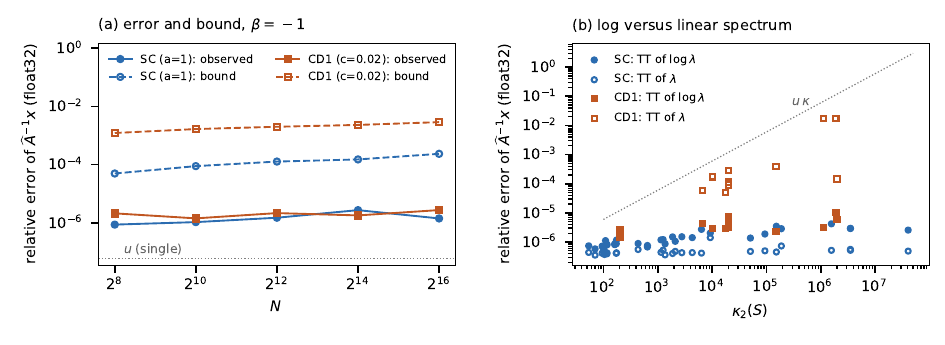}
\caption{Experiment 4, rounding errors in single precision. (a) Observed relative error of $\widehat A^{-1}x$ (maximum over vectors and seeds) and the bound \eqref{eq:fwd} (minimum over vectors and seeds) against $N$. The error changes by at most a factor of $4.4$ with $N$ and stays far below the bound. A solid curve below the dashed curve of its color means that the bound holds. A flat solid curve means that rounding errors do not accumulate with $N$. (b) Error of $\widehat A^{-1}x$ against $\kappa_2(S)$ with the spectrum stored as a QTT of $\log\lambda$ (filled) or of $\lambda$ (open). The linear form has errors up to about $\uu\kappa$ (dotted) for CD1, whose QTT of $\lambda$ cancels, but not for the Kronecker-product spectra of SC. An open mark above the filled marks of its family means that storing $\lambda$ instead of $\log\lambda$ loses accuracy. Marks that stay flat as $\kappa_2(S)$ grows mean that the error does not follow the condition number.}
\label{fig:s1}
\end{figure*}

The bound held in all $225$ single-precision and $15$ double-precision cases, with ratios between $10^{-4}$ and $0.025$ (Fig.~\ref{fig:s1}(a)). It is pessimistic by a factor of $40$--$10^4$, for CD1 mainly through the factor $(d-1)R+d=71$--$286$, $\bar g$ and $\kappa_2(D)\approx54$, and for SC mostly through the first term of \eqref{eq:fwd}. In single precision, the log-spectral form gave errors between $4\times10^{-7}$ and $1.04\times10^{-5}$ ($\uu=6\times10^{-8}$). Between $N=2^8$ and $2^{16}$, the largest error of a family changed by a factor of $0.85$--$2.1$. The error grew only weakly with $\kappa_2(S)$. For CD1, it grew from $2.7\times10^{-6}$ to $1.04\times10^{-5}$ while $\kappa_2(S)$ grew from $2\times10^2$ to $2\times10^6$, through $\bar g$ and the QTT rank ($9$ to $18$) and not through the transform. The measured $\max_i\bar g_i$ was $4.3$, $9.0$ and $14.3$ for $\kappa_2(S)\approx2\times10^2$, $2\times10^4$ and $2\times10^6$ ($N=2^{16}$), close to $\log\kappa_2(S)$, and $8$--$26$ for SC. In double precision, the errors were at most $3.8\times10^{-15}$.

The comparison of the two spectral forms depends on cancellation (Fig.~\ref{fig:s1}(b)). For CD1, the QTT of $\lambda$ cancels, because its rank-$3$ cores represent a cosine. The linear form then gave errors for $\beta=-1$ of $0.001$--$0.28\,\uu\kappa_2(S)$, up to $1.8\times10^{-2}$ at $c=2\times10^{-6}$, which is $1700$ times the error of the log form. For the Kronecker-product spectra of SC, whose QTT of $\lambda$ cancels little, the linear form was \emph{more} accurate than the log form for $\beta=-1$, by factors of $2.3$--$3.4$ in the maxima. Of the three pre-registered predictions, the bound held in every case (P1). The single-precision target of $10^{-5}$ was narrowly missed ($1.04\times10^{-5}$), and the growth with $N$ was consistent at the end points (P2). The predicted advantage of the log form at $c=2\times10^{-6}$ held only in part, because the factor per size was $58$, $162$, $5368$, $1720$ and $25$ for $N=2^8,\dots,2^{16}$ (P3).

%% file: tables/tab_functions.tex
\begin{tabular}{llcccr}
\toprule
 & format & ranks & KiB & max relF & time\\
\midrule
CD1 & \STL{} & 10 / 10 & 8.9 / 8.9 & $3.8\times10^{-14}$ & 4.0 \\
 & transform + dense $\lambda$ \cite{lynch1964,buzbee1970} & --- / --- & 8.2 / 8.2 & $9.6\times10^{-14}$ & --- \\
 & QTT of exact $f(A)$ \cite{oseledets2011tt}, $10^{-10}$ & 3 / 19 & 2.4 / 33.7 & $\le10^{-10}$ & --- \\
 & TT Newton--Schulz \cite{newtonschulz_tt}, $10^{-10}$ & --- / --- & 2.4 / 35.9 & $2.1\times10^{-10}$ & 30.5 \\
 & TT Newton--Schulz \cite{newtonschulz_tt}, $10^{-12}$ & --- / --- & 2.4 / 53.2 & $4.4\times10^{-12}$ & 33.6 \\
\midrule
CD2 & \STL{} & 16 / 16 & 15.2 / 15.2 & $5.7\times10^{-14}$ & 4.3 \\
 & transform + dense $\lambda$ & --- / --- & 8.2 / 8.2 & $5.2\times10^{-14}$ & --- \\
 & QTT of exact $f(A)$, $10^{-10}$ & 4 / 44 & 2.8 / 139.8 & $\le10^{-10}$ & --- \\
 & TT Newton--Schulz, $10^{-10}$ & --- / --- & 2.8 / 141.1 & $1.9\times10^{-10}$ & 60.2 \\
 & TT Newton--Schulz, $10^{-12}$ & --- / --- & 2.8 / 163.3 & $2.1\times10^{-12}$ & 49.3 \\
\midrule
CI & \STL{} & 24 / 24 & 19.1 / 19.1 & $9.7\times10^{-14}$ & 2.6 \\
 & transform + dense $\lambda$ & --- / --- & 8.2 / 8.2 & $1.4\times10^{-13}$ & --- \\
 & QTT of exact $f(A)$, $10^{-10}$ & 11 / 14 & 14.8 / 22.1 & $\le10^{-10}$ & --- \\
 & TT Newton--Schulz, $10^{-10}$ & --- / --- & 14.8 / 72.4 & $4.5\times10^{-9}$ & 120.2 \\
 & TT Newton--Schulz, $10^{-12}$ & --- / --- & 18.1 / 58.8 & $2.6\times10^{-11}$ & 130.1 \\
\bottomrule
\end{tabular}

%% file: tables/E01_cd1_cost.tex
\begin{tabular}{lrrrrrl}
\toprule
method & setup (s) & $A^{-1}$ & $A^{1/2}$ & $A^{-1/2}$ & max err & $n^*$ ($A^{-1}$/$A^{1/2}$/$A^{-1/2}$)\\
\midrule
\STL{} (TT rank 24, 74.5 KiB) & 178.7 & 0.625 & 0.573 & 0.584 & $8.5\times10^{-14}$ & ---/---/--- \\
transform + dense $\lambda$ \cite{lynch1964,buzbee1970} & 17.8 & 0.643 & 0.638 & 0.601 & $3.9\times10^{-13}$ & 73281$^\ddagger$/19604/74424$^\ddagger$ \\
Zolotarev \cite{hale2008}, banded solves ($n=12/12$) & 0.023 & --- & 0.379 & 0.409 & $1.5\times10^{-13}$ & ---/never/never \\
Chebyshev \cite{shuman2018chebyshev}, products ($p=196/135/180$) & 0.013 & 3.61 & 2.94 & 3.47 & $9.3\times10^{-13}$ & 479/605/495 \\
ext.\ Krylov \cite{druskin1998} (einsum), $10^{-10}$ ($m=44/44$) & 0.000 & --- & 30.6 & 16.9 & $7.1\times10^{-12}$ & ---/48$^\dagger$/88$^\dagger$ \\
ext.\ Krylov \cite{druskin1998} (BLAS), $10^{-10}$ ($m=44/44$) & 0.000 & --- & 6.87 & 4.89 & $7.1\times10^{-12}$ & ---/227$^\dagger$/332$^\dagger$ \\
ext.\ Krylov \cite{druskin1998} (BLAS), $10^{-12}$ ($m=52/52$) & 0.000 & --- & 7.12 & 12.8 & $8.4\times10^{-14}$ & ---/218/117 \\
banded solve \cite{higham2002} & 0.000 & 0.030 & --- & --- & $2.6\times10^{-14}$ & never/---/--- \\
\bottomrule
\end{tabular}

%% file: sec_scope.tex
\section{Where the Construction Succeeds and Fails}
\label{sec:scope}
Section~\ref{sec:num} tested operators that have the assumed structure. This section tests the construction on new instances, on operators without the structure and on a signal-processing model, and it measures the limits of Section~\ref{sec:class}.

\subsection{Held-out construction and certificates}
\label{sec:num-cert}
We ran the frozen Algorithm~\ref{alg:build} once on new instances ($N=256$, seeds $0$--$9$, and $0$--$4$ for P2). All instances of F1, P2m, P2w (selected depth $6$), P1 (bit order found) and FC, and $9$ of $10$ FH instances were accepted, with $\relF(A),\relF(A^{-1})\le4.3\times10^{-13}$ and median times of $16$--$129$~s. For P2, whose circuit $C_U$ has depth $7$, $2$ of $5$ instances were accepted. Planted gates with random determinants were found in $0$ of $10$ instances, because the updates preserve determinants and only the orientations of the first layer are searched. Rejected runs had $\relF(A)=0.010$--$0.83$. For CD1, CD2 and CI ($N=1024$), held-out seeds $0$--$4$ gave the same ranks and storage, with $15$ of $15$ runs accepted and errors below $1.4\times10^{-13}$.

The certificate separated accepted from rejected fits. Over $225$ development runs, accepted runs had true errors of at most $4.3\times10^{-13}$ and rejected runs at least $2.3\times10^{-6}$. Over $14$ runs, the ratio $\eta/\relF(A)$ lay in $[0.86,1.13]$. For CD1, CD2 and CI at $N=1024$, $\hat\varepsilon$ agreed with $\nrm{S-\widehat S}$ within $6\%$. The bounds of Corollary~\ref{cor:fcert} for $A^{-1}$ and $A^{\pm1/2}$ were $10$--$11$ times the true errors for CI ($\kappa_2(D)=1$) and $90$--$7100$ times for CD1 and CD2 ($\kappa_2(D)=54$ and $286$). The constructions used $72$ (CI) to about $3100$ (P1) products at $N=256$, where a dense eigendecomposition from $N$ products takes only $0.07$--$0.33$~s.

\subsection{Operators without the assumed structure}
\label{sec:scope-rejected}
Operators outside the class were rejected. For a variable-coefficient diffusion operator (VS), a symmetric Toeplitz matrix with the CI kernel (TP) and a random perturbation of the identity (RD), the training residuals were $0.09$--$0.44$. Strongly disordered Heisenberg chains ($N=256$), whose eigenvectors are only approximately shallow circuits \cite{pollmann2016}, gave $\relF(A)=0.04$--$0.14$ and were also rejected. For these chains, circuit fits at depths $4$--$8$ reduced $\relF(A)$ to $0.038$--$0.14$, against $0.12$--$0.19$ for the best diagonal approximation in the same basis. Their $\relF(A^{-1})$ was $0.12$--$0.58$, against $0.60$--$0.69$ for the inverse of that diagonal, still far from the acceptance level. For four symmetric positive definite families (two Gaussian kernels KER-s and KER-w, a graph Laplacian GL2 and a Jacobi matrix AR, $N=256$), fits at depths $L\le8$ show that the transform does most of the diagonalization and that shallow circuits reduce the defect substantially only for KER-w. Negative powers failed, with $\relF(H^{-1})=0.39$--$61$ at seed $0$ and $L=8$. For the kernels, this failure comes from the sketched spectrum, because the same circuits with the exact diagonal give $0.08$--$0.19$. QTT, by contrast, represents $H^{-1}$ to any accuracy, though at $10^{-10}$ with about as much storage as the dense matrix or more.

Near the class, the circuits improved the operator but not its inverse. For VS with $a=1+a_0\sin2\pi x$ and $a_0\in\{0.01,0.05,0.1,0.3\}$, fits at depths $4$, $6$ and $8$ had $\eta_{\rm tr}=7.6\times10^{-3}$--$0.12$, far above $\tau$. For every $a_0$, their $\relF(A^{-1})$ was $3.8$--$36$ times that of the selected transform with the exact dense diagonal. The circuit fits approximated $A$ itself better ($\relF(A)$ $1.7$--$2.5$ times smaller for $a_0\ge0.05$) but $A^{-1}$ worse.

\subsection{Whitening of spiked covariances}
\label{sec:scope-spiked}
Corollary~\ref{cor:spiked} predicts that spiked population covariances with circuit-structured spike directions are STeLLAR matrices for every function. We took $\Sigma=\sigma^2I+\sum_j\theta_jv_jv_j^\top$ with $\sigma^2=0.5$ and $\theta_j\sim U[10,50]\sigma^2$. The spike directions were $v_j=Ce_{a_j}$ for a planted depth-$3$ circuit (JLOC), $v_j=\Phi Ce_{a_j}$ with the DST-I $\Phi$ (JDST), or Haar-random vectors (JRAND), on held-out seeds $0$--$4$ at $N=256$ with $s\in\{2,4\}$ spikes for JLOC and $s=2$ for JDST and JRAND, and with one JLOC instance at $N=1024$. Algorithm~\ref{alg:build} accepted all $16$ structured instances ($2.7$--$4.2$ KiB, $\eta\le1.9\times10^{-13}$) and rejected all Haar instances ($\eta=1.5$--$2.9$). The functions $\Sigma^{\pm1}$, $\Sigma^{\pm1/2}$, $\exp(-\Sigma/\lmax)$ and $\log\Sigma$ had errors of at most $9.6\times10^{-14}$, and the QTT ranks of $\log|f(\hat\omega)|$ were at most $s+1$, as Corollary~\ref{cor:spiked} states. However, a structure-agnostic identity-plus-low-rank form \cite{beckermann2018} from a few Lanczos steps gave all six functions on all instances, JRAND included, with errors of at most $5.5\times10^{-14}$ and $4.0$--$16.0$ KiB from $3$--$6$ products. STeLLAR is smaller only because the spike directions are circuit-structured ($1.5$--$2.3$ times at $N=256$ and $4.5$ times at $N=1024$), and it uses more than $54$ products. For spiked covariances, the identity-plus-low-rank form is therefore the method of choice. Sample covariances are not of the assumed form, and fixed-depth fits had training residuals of $0.15$--$0.52$.

\subsection{Spikiness and depth}
\label{sec:scope-tradeoffs}
\begin{figure}[!t]
\centering
\includegraphics[width=\columnwidth]{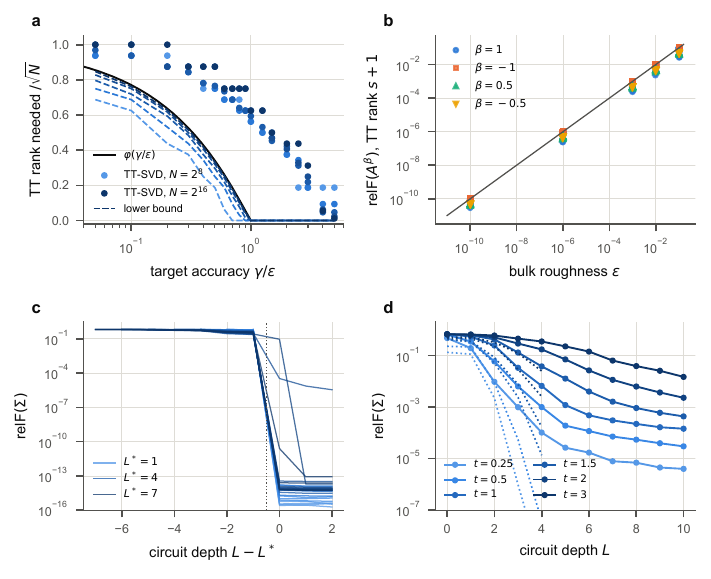}
\caption{Spikiness (top) and depth (bottom). (a) QTT rank needed for $\nrm{\log\lambda-g}_\infty\le\gamma$ with a rough bulk ($\sigma_\nu=10^{-2}$, $s=2$), for the TT-SVD (dots), the bound of Proposition~\ref{prop:roughness}(ii) (dashed) and its quarter-circle limit $\varphi$ (solid). Accuracy below the roughness costs a fraction of $\sqrt N$ ranks. A value near $1$ means that the QTT needs about $\sqrt N$ ranks and thus barely compresses the log-spectrum. Values near $0$ appear only for targets coarser than the roughness ($\gamma/\varepsilon>1$). (b) $\relF(A^\beta)$ at QTT rank $s+1$ against the roughness $\varepsilon$, with the line $\relF=\varepsilon$. Points close to the line mean that the error is set by the roughness of the bulk, not by the fit. (c) $\relF(\Sigma)$ of the best depth-$L$ fit for spike directions from random depth-$L^*$ circuits ($N=2^{10}$, $28$ instances). The error drops from $0.24$--$0.67$ to below $10^{-10}$ at $L=L^*$ in $26$ of $28$ instances. A drop at $L=L^*$ (zero on the horizontal axis) means that the fit finds the planted circuit at the planted depth. The two lines that stay above $10^{-10}$ at $L=L^*$ are the fits that missed it there. (d) The same for $v=e^{tK}e_a$ (medians of three seeds) with the light-cone bound (dotted). The error decreases continuously with $L$. The depth needed for an accuracy is where the curve of a given $t$ crosses that level. Every curve stays above its dotted lower bound, consistent with Proposition~\ref{prop:lightcone}.}
\label{fig:tradeoffs}
\end{figure}

We measured the two limits of Section~\ref{sec:class} separately (Fig.~\ref{fig:tradeoffs}), the log-spectrum with exact eigenvectors and the circuit with the free spectrum $\omega=\diag(C^\top AC)$. The spectral tests complement those of \cite[Suppl.\ Sec.~S7]{hasegawa2026spectralqt}, which measure rank caps and whitening errors. For $\log\lambda=\log\sigma^2\one+\sum_{j=1}^2h_je_{a_j}+\nu$ with $\nu_i\sim\mathcal N(0,\sigma_\nu^2)$, $\sigma_\nu$ from $10^{-10}$ to $10^{-1}$ and $N=2^8$--$2^{16}$, the TT-SVD at rank $s+1=3$ gave $\relF(A^\beta)/\sigma_\nu=0.86$--$1.00$ for $\beta=-1$ and $0.39$--$0.50$ for $\beta=\frac12$, as Proposition~\ref{prop:roughness}(i) predicts. Accuracy finer than $\sigma_\nu$ needed a sizable fraction of $\sqrt N$ ranks. The rank $\rho_q$ of Proposition~\ref{prop:roughness}(ii) matched the quarter-circle limit ($88$ against $87$ for $N=2^{16}$ and $\gamma=\sigma_\nu/2$), and the TT-SVD needed $2$--$2.5$ times $\rho_q$. A smooth bulk needed only ranks $5$--$11$ for $\gamma=10^{-12}$. With the TT-SVD at rank $2$, a single spike was lost below $h\approx1.2\,\sigma_\nu N^{1/4}$ for all $N=2^{10}$--$2^{18}$.

The depth behaved as Corollary~\ref{cor:cliff} and Proposition~\ref{prop:strang} predict, although the corollary covers only $L^*\le5$ for $d=10$. For $\Sigma=0.5I+15vv^\top$ at $N=2^{10}$ and $v=C^*e_a$ from random depth-$L^*$ circuits ($L^*=1,\dots,7$, four seeds), the best fitted depth-$L$ circuit had $\relF(\Sigma)=0.24$--$0.67$ for every $L<L^*$, and the error dropped below $10^{-10}$ at $L=L^*$ in $26$ of $28$ instances. The light-cone bound held everywhere, but just below the cliff it was much smaller than the fitted error ($0.01$ against $0.3$ for $L^*=5$ and $L=4$), so Proposition~\ref{prop:lightcone} does not explain the height of the cliff. For $v=e^{tK}e_a$, the error instead decreased continuously with $L$, and $\relF(\Sigma)\le10^{-2}$ needed $L=2$, $3$, $4$, $6$ and $8$ for $t=0.25$, $0.5$, $1$, $1.5$ and $2$. The optimized circuits were more accurate than product-formula circuits, by factors of up to about $120$ against the Strang circuits of Proposition~\ref{prop:strang} and up to about $3700$ against first-order Lie--Trotter circuits.

%% file: sec_discussion.tex
\section{Discussion}
\label{sec:discussion}
The results answer the three questions of Section~\ref{sec:intro}. For Q1, the construction detected the transform and the similarity of application operators from products alone up to $N=65536$, and it detected the transform of a Schur complement that only products expose (Experiment~2). The certificate separated accepted from rejected fits in all $225$ development runs (Section~\ref{sec:num-cert}). For Q2, entrywise compression of each power needs ranks that grow like $4^L$ for circuit eigenbases (Theorem~\ref{thm:ttrank}, restated from \cite[Suppl.\ Thm.~5]{hasegawa2026spectralqt}, and Experiment~1). A learned eigenbasis with one QTT log-spectrum instead served all powers at the storage of one member. On planted circuit matrices, one representation of a few KiB served fourteen functions with errors below $4\times10^{-13}$ (Experiment~3). For Q3, the bound of Theorem~\ref{thm:stability} held in all $240$ tested cases (Experiment~4).

We attribute these results to the separation of the eigenbasis from the spectrum. Once $D$, $T$ and $C$ are fixed, every function changes only the diagonal, and every power changes the diagonal only by scaling one QTT \eqref{eq:closure}. The per-signal error is therefore uniform in the exponent \eqref{eq:uniform}, as in \cite{hasegawa2026spectralqt}, and one certificate bounds every power (Corollary~\ref{cor:fcert}). In our tests, the construction succeeded when the eigenvectors were a dictionary transform times a shallow circuit. Variable projection then reduces the fit to an optimization over few gates, and the diagonalization defect \eqref{eq:defect} can reach rounding level.

The advantage is therefore not that STeLLAR is faster or of lower rank for one function. For one function and few vectors, banded solvers, rational approximations and Krylov methods are faster (Table~\ref{tab:e01cost}), and the log-spectral QTT has about the rank of the largest power (Experiment~1). On grids, \cite[Sec.~VII]{hasegawa2026spectralqt} likewise found that a direct approximation of one non-integer power needs about the rank of the log-spectrum. The advantage is that one certified representation serves the whole family without further products. Against a shared Krylov basis, the gain per vector comes from the Krylov dimension of the most demanding function and from costly products, not from the number of functions (Proposition~\ref{prop:amortized}, Experiment~3).

Two results differ from what one might expect. First, the circuits mattered only on planted matrices. On every accepted application operator, the gates stayed at the identity except once, and fast diagonalization with the detected $T$ and $D$ was equally accurate and cheaper to set up ($17.8$ against $178.7$~s for CD1). For these operators, STeLLAR acts as a certified detector of fast diagonalization, which is useful only when the structure is not known in advance. Second, the log form was not always more accurate in floating point. It helped for spectra whose QTT cancels, such as the cosine spectrum of CD1, but the linear form was more accurate for Kronecker-product spectra (Experiment~4). Near the class, moreover, circuits improved $A$ but not $A^{-1}$ (Section~\ref{sec:scope-rejected}), so the quality of the eigenvectors cannot be judged from the error of $A$ alone.

STeLLAR can pay off when four conditions hold together. The operator is available only through products, so that $T$ and $D$ must be detected. Its eigenvectors are a dictionary transform times a shallow circuit, and its log-spectrum has a low QTT rank at the target accuracy. Several functions are needed for many vectors, and products are costly. The Schur complement met the first and the last conditions without circuits and paid off after about two vectors against a shared basis. Without circuits, however, the detected transform with a dense eigenvalue vector is the simpler choice. When $T$ is known, fast diagonalization is simpler still, and the certificate of Corollary~\ref{cor:fcert} applies to it as well. For spiked covariances, the identity-plus-low-rank form is preferable (Section~\ref{sec:scope-spiked}).

Several limitations remain. We know no application operator in which the circuit is essential and the fit is accepted. All constructions that needed circuits used the dense path, and the matrix-free path was tested only without circuits. The gate search has no convergence guarantee, and it found only $2$ of $5$ planted depth-$7$ circuits and no circuits whose gates had random determinants. The certified bounds often exceeded the target, up to $7.8\times10^{-10}$ at $N=65536$. The target was therefore reached as measured, except for CI with $1.1\times10^{-12}$, but not as certified. The bounds also grow with $\kappa_2(D)$, which grows exponentially with the P\'eclet number, and we tested only $\mathrm{Pe}\in\{2,4\}$. As a format, STeLLAR gives up two properties of TT and TR, a rank that can be raised until every matrix is represented and closure under sums and products. Finally, we did not compare block \cite{frommer2017block}, deflated \cite{stathopoulos2010eigcg}, recycled \cite{soodhalter2020,burke2024recycling} or sketched \cite{guttel2023sketching} Krylov methods, which could lower the flop ratios and raise the break-even counts of Experiment~3.

%% file: sec_conclusion.tex
Spectral QT \cite{hasegawa2026spectralqt} serves all powers of an operator with one compressed log-spectrum when its eigenbasis is known. STeLLAR learns this eigenbasis from matrix--vector products as a positive diagonal similarity, a fast transform from a dictionary and a shallow circuit of $4\times4$ orthogonal gates, and it keeps the log-spectrum as one QTT. All real powers then share these factors and the QTT ranks, an independent sketch certifies every construction, and the application is mixed forward--backward stable.

The essential difference from entrywise TT compression lies in what is stored. A TT approximation needs one representation per power, with ranks up to $4^L$ for depth-$L$ circuit eigenbases \cite[Suppl.\ Thm.~5]{hasegawa2026spectralqt}, whereas STeLLAR stores $O(Ld)$ gate parameters and one log-spectrum for the whole family. Against fast diagonalization, STeLLAR adds the detection of the transform and the similarity, the circuits and the certificate.

In the experiments, STeLLAR detected and certified the structure of convection--diffusion, circulant and Schur-complement operators from products, with errors of at most $1.1\times10^{-12}$ up to $N=65536$. On planted circuit matrices with costly products, one representation served fourteen functions with errors below $4\times10^{-13}$ and $3.7$--$8.6$ times fewer flops per vector than a shared Lanczos basis, an advantage that shrinks with the number of functions. In single-precision tests on exact representations, the rounding errors stayed within the proved bound.

The construction has no convergence guarantee, and the circuits were essential only on planted matrices. Against a shared Krylov basis, the construction paid off only after $9\times10^2$--$2.3\times10^4$ vectors on the planted circuit matrices, and after about two vectors for the Schur complement.

Future work will search for applications in which the circuit is essential, such as many-body localized spin chains, construct circuits matrix-free at large $N$, and compare with block and recycled Krylov methods. Where its structural conditions hold, a learned eigenbasis can let one compressed log-spectrum serve the entire matrix-function family of an operator that only products expose.

%% file: app_proofs.tex
\section{Proofs}
\label{app:proofs}
Throughout, TT-matrix ranks do not change under $X\mapsto WXW^\top$ for invertible $W=W_1\otimes W_2$ with $W_1$ acting on the bits $\le q$ and $W_2$ on the bits $>q$, and $r_q(\diag(x))=r_q(x)$, since $\diag(x)\uf q$ is $x\uf q$ padded with zeros.

\subsection{Ranks of circuit matrices (Section~\ref{sec:negative})}
\begin{proof}[Proof of Lemma~\ref{lem:ent}]
We have $r_q(T^\top x)=r_q(Ce_j)$ and $r_q(e_j)=1$. Gates that do not act on $(q,q+1)$ do not change $r_q$, and a gate on $(q,q+1)$ has operator Schmidt rank at most $4$. The first such gate gives rank at most $2$ for odd $q$, because in layer $1$ it acts on a product state, and at most $4$ for even $q$. Each later one multiplies the rank by at most $4$. This gives $2\cdot4^{c_q-1}=2^{m_q}$ or $4^{c_q}=2^{m_q}$, and $r_q=1=2^{m_q}$ if $c_q=0$. Finally, $r_q\le2^{\min(q,d-q)}$.
\end{proof}

\begin{proof}[Proof of Theorem~\ref{thm:ttrank}]
Parts~(i)--(iii), except the TR bound, are \cite[Suppl.\ Thm.~5]{hasegawa2026spectralqt}. We repeat the proof because the proof of Lemma~\ref{lem:genericschmidt} uses its reduction.

(i) Operator Schmidt ranks across the cut $q$ are submultiplicative. They equal $1$ for Kronecker products of one-bit operators and for gates not acting on $(q,q+1)$, and they are at most $4$ for a gate on $(q,q+1)$. Write $A^\beta=K_L\cdots K_2(K_1\Lambda^\beta K_1^\top)K_2^\top\cdots K_L^\top$. If $q$ is even, the middle factor is a Kronecker product across $q$ and has rank $1$. If $q$ is odd, the middle factor is a Kronecker product of operators on disjoint bit sets, one of which is the $4\times4$ operator $u(\Lambda_q\otimes\Lambda_{q+1})u^\top$ on the bits $q,q+1$, whose operator Schmidt rank across the cut is at most $4$. Every later layer that contains the gate on $(q,q+1)$ multiplies the rank by at most $16$, which gives $4^{o_q}16^{c_q-o_q}=4^{m_q}$. If $c_q=0$, no factor crosses the cut and $r_q(A^\beta)=1$.

(ii) $\beta\log\Lambda_{ii}=\beta\sum_k\log\lambda_{k,i_k}$ is affine in the bits and hence has QTT rank at most $2$.

(iii) \emph{Reduction.} With $m=m_q$, the layers $\ell>m$ contain no gate crossing the cut and can be removed. Let $I_\ell=\{q-m+\ell,\dots,q+1+m-\ell\}$ and call the gates of $K_\ell$ inside $I_\ell$ \emph{cone gates} ($\ell\le m$). Since $m\equiv q\pmod2$ and $m\le\min(q,d-q)$, no gate of $K_\ell$ straddles an endpoint of $I_\ell$, so $K_m\cdots K_1=\mathcal N\widetilde C$, where the non-cone gates $\mathcal N$ do not cross the cut. They are removed together with the factors of $\Lambda^\beta$ outside $I_1$. Thus $r_q(A^\beta)=r_m(\widetilde A^\beta)$ for $\widetilde A^\beta=\widetilde C\widetilde\Lambda^\beta\widetilde C^\top$ on the $2m$ bits of $I_1$ with the cut in the middle.

\emph{Witness.} Write $\diag(\lambda_{k,0}^\beta,\lambda_{k,1}^\beta)=a_kI+b_kZ$ with $Z=\diag(1,-1)$, $a_k>0$ and $b_k\ne0$ (for $\lambda_{k,0}\ne\lambda_{k,1}$ and $\beta\ne0$), and let $X$ be the bit flip. Put the real Bell gate $u_{\rm B}=\frac1{\sqrt2}\left[\begin{smallmatrix}1&0&1&0\\0&1&0&1\\0&1&0&-1\\1&0&-1&0\end{smallmatrix}\right]$ in layer $1$, so that $u_{\rm B}(Z\otimes I)u_{\rm B}^\top=X\otimes X$ and $u_{\rm B}(I\otimes Z)u_{\rm B}^\top=Z\otimes Z$. Each layer-$1$ block is then $\sum_{\sigma\in\{I,X,Z,XZ\}}\kappa_\sigma\,\sigma\otimes\sigma$ with all $\kappa_\sigma\ne0$. Put swaps in all later cone gates. They move the two members of each pair in opposite directions until they leave the cone (by the induction in the proof of Lemma~\ref{lem:genericschmidt}), so that every left member ends at a position $\le q$ and every right member at a position $>q$. Hence $\widetilde A^\beta=\sum_\sigma\kappa(\sigma)P_{\rm left}(\sigma)\otimes P_{\rm right}(\sigma)$, $\sigma\in\{I,X,Z,XZ\}^m$, with $\kappa(\sigma)=\prod_j\kappa_{\sigma_j}\ne0$, where $P_{\rm left}$ and $P_{\rm right}$ are bijections onto the trace-orthogonal products of $I,X,Z,XZ$ on each side. The rank is $4^m$.

\emph{Genericity.} For fixed $\beta\ne0$, the sum of the squares of all $4^m\times4^m$ minors of $(A^\beta)\uf q$ is real analytic on $O(4)^{n_C}\times(0,\infty)^{2d}$, and it vanishes exactly where $r_q(A^\beta)<4^m$. Each connected component, which is a choice of $\det u=\pm1$ per gate, contains a witness. In layer $1$, $u\mapsto u\diag(1,1,1,-1)$ flips $\det u$ and leaves $u(\cdot)u^\top$ unchanged on diagonal matrices. In later layers, conjugation by $\mathrm{swap}\cdot\diag(1,1,1,-1)$ (determinant $+1$) maps $X^{x_1}Z^{z_1}\otimes X^{x_2}Z^{z_2}$ to $\pm X^{x_2}Z^{z_2+x_1}\otimes X^{x_1}Z^{z_1+x_2}$, so $P_{\rm left}$ and $P_{\rm right}$ remain bijections. A real-analytic function that is nonzero at one point of a connected manifold vanishes only on a null set, by \cite{mityagin2020} applied in analytic charts, which gives the first claim. For fixed generic parameters, the function is analytic in $\beta$ and nonzero at $\beta=1$, so it vanishes only on a discrete set of $\beta$. If $d\ge2L$, the cut $q=L$ has $m_q=L\le\min(q,d-q)$, and the TR bound follows from $r^{\rm TR}_0r^{\rm TR}_L\ge r_L(A^\beta)=4^L$.
\end{proof}
Numerical ranks at a tolerance can be smaller than $4^{m_q}$. The singular values of the witness unfolding are products of per-bit factors, which are small when the contrast $|\tanh(\tfrac\beta2\log(\lambda_{k,0}/\lambda_{k,1}))|$ of bit $k$ is small, as for the ranks at $L\ge4$ in Fig.~\ref{fig:storage}(a).

\begin{lemma}
\label{lem:genericschmidt}
For a cut $q$ and $\bar m=\min(m_q,q,d-q)$ at depth $L^*$, the set of gates $u\in SO(4)^{n_C}$ with $r_q(C^*(u)e_a)<2^{\bar m}$ is either all of $SO(4)^{n_C}$ or a closed null set. It is a null set if $m_q\le\min(q,d-q)$, in particular for $q=L^*$ if $d\ge2L^*$.
\end{lemma}
\begin{proof}
The condition is the vanishing of the sum $\Phi_q(u)$ of the squares of all $2^{\bar m}\times2^{\bar m}$ minors of $(C^*(u)e_a)\uf q$. This sum is a polynomial in the gate entries and hence real analytic on the connected manifold $SO(4)^{n_C}$, so unless it vanishes identically, its zero set is a closed null set \cite{mityagin2020}. One point with $\Phi_q\ne0$ suffices. For $m=m_q\le\min(q,d-q)$, the reduction in the proof of Theorem~\ref{thm:ttrank}(iii) applies to the vector $C^*e_a$, so $r_q(C^*e_a)$ is the Schmidt rank across the middle of $\widetilde Ce_{a'}$ on the $2m$ bits of $I_1$, numbered $1,\dots,2m$, where $a'$ is the restriction of $a$ to these bits. Take identities for the other gates, $u_{\rm B}\diag(1,1,1,-1)$ for the cone gates of layer $1$, and $\mathrm{swap}\cdot\diag(1,1,1,-1)$ for the cone gates of the layers $2,\dots,m$. Both have determinant $+1$, since $\det u_{\rm B}=\det\mathrm{swap}=-1$. Each column of $u_{\rm B}$ is $(e_0\otimes e_c\pm e_1\otimes e_{1-c})/\sqrt2$ with $c\in\{0,1\}$, so after layer $1$ the state is $2^{-m/2}\sum_{x\in\{0,1\}^m}\pm\bigotimes_{j=1}^m(e_{x_j}\otimes e_{x_j\oplus c_j})$, with pair $j$ on the bits $(2j-1,2j)$. The later gates map basis vectors to signed basis vectors and exchange the two bits of each cone gate, which in layer $\ell$ acts on $(p,p+1)$ with $p\equiv\ell\pmod2$ and $\ell\le p<p+1\le2m+1-\ell$. By induction over $\ell$, the left member of pair $j$ moves one bit to the left in each layer $\ell=2,\dots,j$ and then lies outside the cone, and the right member moves one bit to the right in each layer $\ell=2,\dots,m+1-j$ and then lies outside the cone. They end at the bits $j\le m$ and $m+j>m$. Hence $\widetilde Ce_{a'}=2^{-m/2}\sum_x\pm\,e_x\otimes e_{x\oplus c}$, whose unfolding across the middle is $2^{-m/2}$ times a signed permutation matrix of rank $2^m$.
\end{proof}

\emph{Log-spectra of Kronecker sums.} Let $A=H_1\otimes I+I\otimes H_2$ with factor eigenvalues $\ell_a$ and $\rho_b$. For $\rho_b=t\rho'_b$ with fixed distinct $\rho'_b>0$, an $m\times m$ minor of $[\log(\ell_a+\rho_b)]$ behaves like $t^{-m(m-1)/2}\log t$ times two Vandermonde determinants as $t\to\infty$. Hence the minor does not vanish identically, and since it is real analytic in the eigenvalues, $\log\lambda$ has the ranks of $A^{-1}$ for eigenvalues outside a null set. This also follows from \cite[Thms.~1 and~2]{hasegawa2026spectralqt}.

\subsection{Closure, construction and certificate (Section~\ref{sec:method})}
\begin{proof}[Proof of Proposition~\ref{prop:closure}]
(i) follows from $T^\top T=C_U^\top C_U=C_V^\top C_V=I$ and $\zeta^2=\one$. For (ii) and (iii), $\widehat S=D^{-1}\widehat AD=TC\diag(\omega)C^\top T^\top$ is an orthogonal eigendecomposition with real eigenvalues, so $f(\widehat S)=TC\diag(f(\omega))C^\top T^\top$ and $f(\widehat A)=Df(\widehat S)D^{-1}$ \cite[Thm.~1.13]{higham2008}. Moreover, $\omega^\beta=\zeta^\beta\odot e^{\beta g}$ and $\beta g_i=(\beta G_1[i_1])G_2[i_2]\cdots G_d[i_d]$. For (iv), $|\lambda_i^\beta-e^{\beta g_i}|=\lambda_i^\beta|1-e^{\beta(g_i-\log\lambda_i)}|$ and $|1-e^{x}|\le e^{|x|}-1$.
\end{proof}

\begin{proof}[Proof of \eqref{eq:Mbeta} and \eqref{eq:uniform}]
With $Q^\top SQ=\diag(\lambda)$ and $e^{\beta g}=\lambda^\beta\odot e^{-\beta\delta}$, we have $A^\beta-\widehat A^\beta=DQ\diag(\lambda^\beta\odot(1-e^{-\beta\delta}))Q^\top D^{-1}$, and inserting $Q^\top D^{-1}DQ=I$ between the two diagonal factors gives \eqref{eq:Mbeta}. The norm of the first factor of \eqref{eq:Mbeta} is at most $\nrm D_2\nrm{D^{-1}}_2\max_i|1-e^{-\beta\delta_i}|\le\kappa_2(D)(e^{|\beta|\gamma}-1)$, which gives \eqref{eq:uniform}.
\end{proof}

\begin{proof}[Proof of Proposition~\ref{prop:sketch}]
With the projector $P_{W_i}$ onto $W_i$, $\cR_i=(I-P_{W_i})\sum_{j\ne i}B_{ij}W_j$. The vector $\sum_{j\ne i}B_{ij}W_j\sim\mathcal N(0,\nrm{\offdiag(B)_i}^2I_k)$ is independent of $W_i$, since $W=V^\top\Omega$ is Gaussian for every orthogonal $V$ independent of $\Omega$. The expected squared norm of the projection of an isotropic Gaussian vector onto a fixed $(k-1)$-dimensional subspace is $(k-1)$ times its variance. The second claim follows from $T^\top Y=(T^\top ST)(T^\top\Omega)$.
\end{proof}

\begin{proof}[Proof of Proposition~\ref{prop:cert}]
We have $\nrm{E\Omega'}^2=\sum_{t,j}\sigma_j^2z_{tj}^2$ with the singular values $\sigma_j$ of $E$ and independent standard normal $z_{tj}$ \cite{avron2011}. The tail bound follows from \cite[Lemma~1]{laurent2000} with the weights $\sigma_j^2$.
\end{proof}

\begin{lemma}[error transfer, cf.~\cite{kittaneh1985}]
\label{lem:transfer}
Let $A=DSD^{-1}$ and $\widehat A=D\widehat SD^{-1}$ with symmetric $S$ and $\widehat S$, and let $f$ be Lipschitz on an interval $J\supseteq\Lambda(S)\cup\Lambda(\widehat S)$. Then $\nrm{f(A)-f(\widehat A)}\le\kappa_2(D)\Lip_J(f)\nrm{S-\widehat S}$.
\end{lemma}
\begin{proof}
Let $S=\sum_i\lambda_iu_iu_i^\top$ and $\widehat S=\sum_j\mu_jv_jv_j^\top$. Then
\begin{align*}
\nrm{f(S)-f(\widehat S)}^2&=\textstyle\sum_{i,j}(f(\lambda_i)-f(\mu_j))^2(u_i^\top v_j)^2\\
&\le\Lip_J(f)^2\textstyle\sum_{i,j}(\lambda_i-\mu_j)^2(u_i^\top v_j)^2\\
&=\Lip_J(f)^2\nrm{S-\widehat S}^2,
\end{align*}
and $f(A)-f(\widehat A)=D(f(S)-f(\widehat S))D^{-1}$.
\end{proof}

\begin{proof}[Proof of Corollary~\ref{cor:fcert}]
Apply Proposition~\ref{prop:cert} to $S-\widehat S$. On the resulting event, Weyl's inequality places $\Lambda(S)$ and $\Lambda(\widehat S)$ in $J=[\min\omega-\varepsilon_{\rm up},\max\omega+\varepsilon_{\rm up}]\subset(0,\infty)$, on which $\Lip_J(t^\beta)=|\beta|\max\{(\min J)^{\beta-1},(\max J)^{\beta-1}\}$. Lemma~\ref{lem:transfer} completes the proof.
\end{proof}

\begin{proof}[Proof of Proposition~\ref{prop:recovery}]
(i) $Z=T^\top S\Omega=\diag(\lambda)T^\top\Omega=\diag(\lambda)W$, so $Z_i=\lambda_iW_i$ and $\delta_i=\lambda_i$ whenever $W_i\ne0$, and the residual vanishes. For a Gaussian $\Omega$, $W$ is Gaussian and its rows are nonzero almost surely.
(ii) The computed quantities are $\widehat Z=T^\top\widehat Y+E_Z$ with $\nrm{E_Z}\le\varepsilon_T(1+\varepsilon_S)\nrm S_2\nrm\Omega$ and $\widehat W=T^\top\Omega+E_W$ with $\nrm{E_W}\le\varepsilon_T\nrm\Omega$. Since $T^\top S\Omega=\diag(\lambda)(\widehat W-E_W)$, the matrix $F:=\widehat Z-\diag(\lambda)\widehat W=T^\top E_Y+E_Z-\diag(\lambda)E_W$ satisfies $\nrm F\le(\varepsilon_S+2\varepsilon_T+\varepsilon_S\varepsilon_T)\nrm S_2\nrm\Omega$, using $\nrm{\diag(\lambda)}_2=\nrm S_2$. With exact row inner products, $\hat\delta_i-\lambda_i=\langle F_i,\widehat W_i\rangle/\nrm{\widehat W_i}^2$, so $|\hat\delta_i-\lambda_i|\le\nrm{F_i}/\nrm{\widehat W_i}$ and $\sum_i\nrm{\widehat W_i}^2(\hat\delta_i-\lambda_i)^2\le\nrm F^2$.
\end{proof}

\subsection{Stability and cost (Sections~\ref{sec:stab} and~\ref{sec:cost})}
We use two standard facts \cite[Chap.~3]{higham2002}. For $B\in\R^{p\times n}$ and $C\in\R^{n\times q}$, $|\fl(BC)-BC|\le\gamma_n|B||C|$ entrywise, in any order of summation, and $\gamma_j+\gamma_k+\gamma_j\gamma_k\le\gamma_{j+k}$.
\begin{proof}[Proof of Theorem~\ref{thm:stability}]
\emph{One gate.} After a permutation of the entries, a gate $\hat u_p$ is block diagonal with $N/4$ copies of $u$ acting on disjoint blocks $z_b\in\R^4$. The computed block satisfies $|\fl(\tilde uz_b)-\tilde uz_b|\le\gamma_4|\tilde u||z_b|$, so $\nrm{\fl(\tilde uz_b)-\tilde uz_b}\le\gamma_4\nrm{\tilde u}_F\nrm{z_b}\le\gamma_4(2+2\mu)\nrm{z_b}$, using $\nrm u_F=2$ and $\nrm{\tilde u-u}_F\le2\nrm{\tilde u-u}_2$. Also $\nrm{(\tilde u-u)z_b}\le\mu\nrm{z_b}$. Summing the squares over the blocks gives $\fl(\hat{\tilde u}_pz)=\hat u_pz+e$ with $\nrm e\le\varepsilon_g\nrm z$.

\emph{A circuit.} Let $z_0=z$ and $z_j=G_jz_{j-1}+e_j$ for the $n_C$ orthogonal gates $G_j$. Then $\nrm{z_j}\le(1+\varepsilon_g)\nrm{z_{j-1}}$, and $z_{n_C}-G_{n_C}\cdots G_1z_0=\sum_jG_{n_C}\cdots G_{j+1}e_j$ has norm at most $\sum_j\varepsilon_g(1+\varepsilon_g)^{j-1}\nrm z=\varepsilon_C\nrm z$. With (A2), the computed $Q^\top z=C^\top(T^\top z)$ and $Qz=T(Cz)$ have errors at most $\varepsilon_T\nrm z+\varepsilon_C(1+\varepsilon_T)\nrm z=\varepsilon_Q\nrm z$.

\emph{The application.} The steps are $\hat a=D^{-1}x+e_1$ with $|e_1|\le\varepsilon_1|D^{-1}x|+O(\uu^2)$ by (A4) and one division, $\hat b=Q^\top\hat a+e_2$ with $\nrm{e_2}\le\varepsilon_Q\nrm{\hat a}$, $\hat c=f(\Lambda)\hat b+e_3$ with $|e_3|\le(\varepsilon_w+\uu)|f(\Lambda)\hat b|+O(\uu^2)$ by (A3), $\hat v=Q\hat c+e_4$ with $\nrm{e_4}\le\varepsilon_Q\nrm{\hat c}$, and $\hat y=D\hat v+e_5$ with $|e_5|\le\varepsilon_1|D\hat v|+O(\uu^2)$. Since $DQf(\Lambda)Q^\top=f(\widehat A)D$ and $DQf(\Lambda)=f(\widehat A)DQ$, these relations give exactly
\begin{gather*}
\hat y=f(\widehat A)(x+\Delta x)+\Delta y,\\ \Delta x=De_1+DQe_2,\qquad \Delta y=DQe_3+De_4+e_5 .
\end{gather*}
Componentwise $|De_1|\le\varepsilon_1|x|+O(\uu^2)|x|$, and $\nrm{DQe_2}\le\kappa_2(D)\varepsilon_Q\nrm x+O(\uu^2)\nrm x$, which bounds $\Delta x$. With $\tilde y=f(\widehat A)(x+\Delta x)$, we have exactly $f(\Lambda)\hat b=Q^\top D^{-1}\tilde y$, so $\nrm{f(\Lambda)\hat b}\le\nrm{D^{-1}}_2\nrm{\tilde y}$. Hence $\nrm{DQe_3}\le\kappa_2(D)(\varepsilon_w+\uu)\nrm{\tilde y}$, $\nrm{De_4}\le\kappa_2(D)\varepsilon_Q\nrm{\tilde y}$ and $\nrm{e_5}\le\varepsilon_1\nrm{\tilde y}$, all up to $O(\uu^2)\nrm{\tilde y}$, which bounds $\Delta y$. For \eqref{eq:fwd}, we bound $f(\widehat A)\Delta x=DQf(\Lambda)(Q^\top e_1+e_2)$ directly by $\kappa_2(D)\nrm{f(\Lambda)}_2(\varepsilon_1+\varepsilon_Q)\nrm x+O(\uu^2)$ and use $\nrm{\tilde y}\le\nrm y+\nrm{f(\widehat A)\Delta x}$ in the bound for $\Delta y$.

\emph{Weights.} The expansion $g_i=G_1[i_1]\cdots G_d[i_d]$ is a chain of $d-1$ products with inner dimensions at most $R$, so by induction $|\fl(g_i)-g_i|\le((1+\gamma_R)^{d-1}-1)\bar g_i\le\gamma_{(d-1)R}\bar g_i$. Then $\fl(\beta\fl(g_i))=\beta g_i+\beta(\fl(g_i)-g_i)+\beta\fl(g_i)\delta$ with $|\delta|\le\uu$, and $\fl(\exp(\cdot))$ adds a relative error $c_e\uu$. Since $e^{x+h}=e^x(1+h+O(h^2))$, this gives \eqref{eq:epsw}. For a general $f$, $C^2$ near each $\omega_i$ and evaluated with relative accuracy $c_f\uu$ as $\hat w_i=\fl(f(\hat\omega_i))$, $\hat\omega_i=\zeta_i\fl(\exp(\fl(g_i)))$, the same steps give $\hat\omega_i=\omega_i(1+\epsilon_i)$ with $|\epsilon_i|\le\gamma_{(d-1)R}\bar g_i+c_e\uu+O(\uu^2)$, and Taylor's theorem gives (A3) with $\varepsilon_w\le\max_i\operatorname{cond}_f(\omega_i)(\gamma_{(d-1)R}\bar g_i+c_e\uu)+c_f\uu+O(\uu^2)$ if $f(\omega_i)\ne0$ for all $i$.
\end{proof}

\begin{corollary}[log-spectral versus linear spectral form]
\label{cor:loglin}
If a positive spectrum is stored as a QTT with cores $H_k$, $\bar\lambda_i=|H_1[i_1]|\cdots|H_d[i_d]|$, $\gamma_{(d-1)R}\bar\lambda_i/\lambda_i\ll1$ for all $i$, and the weights of $f(t)=t^\beta$ are computed as $\fl(\exp(\beta\log\fl(\lambda_i)))$, then $\bar\lambda_i\ge\lambda_i$, and (A3) holds with $\varepsilon_w^{\rm lin}$ as in \eqref{eq:loglin} up to $O(\uu^2+\max_i(\gamma_{(d-1)R}\bar\lambda_i/\lambda_i)^2)$. If the cores are nonnegative, $\bar\lambda=\lambda$.
\end{corollary}
\begin{proof}
As in the last step of the proof of Theorem~\ref{thm:stability}, $\fl(\lambda_i)=\lambda_i(1+\rho_i)$ with $|\rho_i|\le\gamma_{(d-1)R}\bar\lambda_i/\lambda_i<1$, so $\fl(\lambda_i)>0$ and $\log\fl(\lambda_i)=\log\lambda_i+\log(1+\rho_i)$ with $|\log(1+\rho_i)|\le\gamma_{(d-1)R}\bar\lambda_i/\lambda_i+O((\gamma_{(d-1)R}\bar\lambda_i/\lambda_i)^2)$. The logarithm and the product with $\beta$ multiply this by $(1+\delta_1)(1+\delta_2)$ with $|\delta_1|\le c_e\uu$ and $|\delta_2|\le\uu$, so the computed exponent is $\beta\log\lambda_i+h_i$ with $|h_i|\le|\beta|(\gamma_{(d-1)R}\bar\lambda_i/\lambda_i+(1+c_e)\uu|\log\lambda_i|)+O(\uu^2)$. The exponential adds a relative error $c_e\uu$, and $e^{h}=1+h+O(h^2)$. Since $|\sum_\alpha\prod_kH_k[i_k]_\alpha|\le\sum_\alpha\prod_k|H_k[i_k]_\alpha|$, $\bar\lambda_i\ge\lambda_i$, with equality for nonnegative cores.
\end{proof}

\begin{proof}[Proof of Proposition~\ref{prop:cost}]
A gate has $\dim\mathfrak{so}(4)=6$ parameters, the QTT cores have $2R_{k-1}R_k$ entries, and $\log D$ has $d$ slopes. Applying one gate to a vector costs $4$ inner products of length $4$ for each of the $N/4$ blocks, that is, $7N$ flops. A half applies $n_C$ gates, the transform and $D$ or $D^{-1}$. The weights are computed once, the analysis half once per vector, and the synthesis half and the scaling once per vector and function.
\end{proof}

\begin{proof}[Proof of Proposition~\ref{prop:buildcost}]
The loss needs $Z=U^\top Y$ and $W=V^\top\Omega$ at $O(n_gNk)$ flops by Proposition~\ref{prop:cost}, the row inner products at $O(Nk)$, and the expansion of $g$ at $O(NR^2)$. The gradients with respect to the gates are accumulated in one reverse sweep from the output and from the derivative of the loss with respect to it. Because the gates are orthogonal, mapping both arrays through the transposed gate recovers the input of each gate without storing intermediate states, so the sweep costs $O(n_gNk)$ and keeps two $N\times k$ arrays. The gradient with respect to the QTT cores costs $O(NR^2)$, as does a TT-SVD of a vector. The product counts follow from Algorithm~\ref{alg:build}.
\end{proof}

\begin{proof}[Proof of Proposition~\ref{prop:amortized}]
STeLLAR costs $\tau_{\rm con}+\tau_w(m)+nc_S(m)$ and $\mathcal M$ costs $\tau_{\mathcal M}+nc_{\mathcal M}(m)$, so STeLLAR is cheaper if and only if $n(c_{\mathcal M}(m)-c_S(m))>\tau_{\rm con}+\tau_w(m)-\tau_{\mathcal M}$. If the right-hand side is nonnegative, this requires $c_{\mathcal M}(m)>c_S(m)$ and is then equivalent to $n>n^*(m)$. For Lanczos, step $j$ costs one product, $O(N)$ for the recurrence and $8Nj$ for two full reorthogonalizations, in total $kc_A+4Nk^2+O(Nk)$, and each function costs $O(k^2)$ for $f(T_k)e_1$ and $2Nk$ for $V_k(f(T_k)e_1)$. Then $c_{\mathcal M}(m)-c_S(m)=(kc_A+4Nk^2-s_1)+m(2Nk-s_1-N)+O(Nk+mk^2)$.
\end{proof}

\subsection{The class (Section~\ref{sec:class})}
\begin{proof}[Proof of Proposition~\ref{prop:roughness}]
(i) The vector $g^0$ is a sum of $1+s$ vectors of QTT rank one, and $\log\lambda-g^0$ equals $\nu$ outside the labels $a_j$ and $0$ on them. For $D=I$, $\relF(A^\beta)^2=\sum_{i\notin\{a_j\}}\lambda_i^{2\beta}(e^{-\beta\nu_i}-1)^2/\sum_i\lambda_i^{2\beta}$, and $|x|e^{-|x|}\le|e^x-1|\le|x|e^{|x|}$.
(ii) As in \cite[Sec.~IV-E]{hasegawa2026spectralqt}, the unfolding $M_0$ of $c\one+\sum_jh_je_{a_j}$ has rank at most $1+s$, so $Y=g\uf q-M_0$ has rank at most $r_q(g)+1+s$, and $\nrm{\nu\uf q-Y}_F=\nrm{\log\lambda-g}_2\le\gamma\sqrt N$. The Eckart--Young theorem \cite{eckart1936} gives $\operatorname{rank}Y\ge\rho_q$.
\end{proof}

\begin{proof}[Proof of Proposition~\ref{prop:lightcone}]
The columns $x_k=TCe_k$ form an orthonormal eigenbasis of $\widehat A$. By Lemma~\ref{lem:ent} and the Eckart--Young theorem, $\sin\angle(x,x_k)\ge\vartheta^{(L)}(x)$ for every unit $x$ and every $k$.
(i) Let $\xi=\nrm{A-\widehat A}_2<\Delta_j/2$, since otherwise the claim holds because $\vartheta^{(L)}\le1$. By Weyl's inequality, exactly one $\omega_{k_0}$ lies within $\Delta_j/2$ of $\lambda_j$, and $|\omega_k-\lambda_j|>\Delta_j/2$ for $k\ne k_0$. With $q_j=\sum_kc_kx_k$, $\xi^2\ge\nrm{(\widehat A-\lambda_j)q_j}^2=\sum_k(\omega_k-\lambda_j)^2c_k^2\ge\frac{\Delta_j^2}{4}(1-c_{k_0}^2)=\frac{\Delta_j^2}{4}\sin^2\angle(q_j,x_{k_0})$.
(ii) The first inequality holds since $(TC)^\top\widehat A\,TC=\diag(\omega)$. With $w=(TC)^\top v$, $\nrm{\offdiag(\theta ww^\top)}^2=\theta^2(1-\sum_iw_i^4)\ge\theta^2(1-\max_iw_i^2)$, and $\max_iw_i^2=1-\min_i\sin^2\angle(v,x_i)\le1-\vartheta^{(L)}(v)^2$.
\end{proof}

\begin{proof}[Proof of Corollary~\ref{cor:cliff}]
For $L\ge L^*$, take $C=C^*$ padded with identity layers and $\omega=\sigma^2\one+\theta e_a>0$, whose logarithm is a constant plus one spike, of QTT rank at most $2$. For $L<L^*$, the cut $q=L^*$ has $q\equiv L^*\pmod2$ and $\min(q,d-q)=L^*$ since $d\ge2L^*$, so $\min(m_q,q,d-q)=L^*$ at depth $L^*$. The layer $L^*$, which contains the gate on $(q,q+1)$, is missing at depth $L$, so $m_q<L^*$. Outside the null set of Lemma~\ref{lem:genericschmidt}, $v\uf q$ therefore has more than $2^{\min(m_q,q,d-q)}$ nonzero singular values, and $\vartheta^{(L)}(v)>0$. Proposition~\ref{prop:lightcone}(ii) completes the proof.
\end{proof}

\begin{proof}[Proof of Proposition~\ref{prop:strang}]
Let $K_o$ and $K_e$ collect the terms of $K$ with odd and even $p$, and let $C_n=e^{\frac t{2n}K_o}(e^{\frac tnK_e}e^{\frac tnK_o})^{n-1}e^{\frac tnK_e}e^{\frac t{2n}K_o}$. The terms of $K_o$ act on disjoint bit pairs and commute, so $e^{sK_o}$ is one layer of gates $e^{sk_p}\in SO(4)$ on the odd pairs, and likewise for $K_e$. Merging adjacent half steps, $C_n$ has $n+1$ odd and $n$ even layers, so its depth is $2n+1$. For skew-symmetric $X$ and $Y$, the second-order formula satisfies \cite{childs2021}
\begin{multline*}
\bigl\|e^{h(X+Y)}-e^{\frac h2X}e^{hY}e^{\frac h2X}\bigr\|_2\\ \le\tfrac{|h|^3}{12}\nrm{[Y,[Y,X]]}_2+\tfrac{|h|^3}{24}\nrm{[X,[X,Y]]}_2 .
\end{multline*}
With $X=K_o$, $Y=K_e$ and $h=t/n$, all factors are orthogonal, and the errors of the $n$ steps add. The commutator of an even and an odd term is nonzero only for neighboring positions, which gives $\nrm{[K_e,[K_e,K_o]]}_2,\nrm{[K_o,[K_o,K_e]]}_2\le8(d-2)$. Each step therefore contributes at most $|h|^3(d-2)$, and $\nrm{Q-C_n}_2\le(d-2)|t|^3/n^2$. Finally, $A^\beta-\widehat A^\beta=(Q-C_n)\Lambda^\beta Q^\top+C_n\Lambda^\beta(Q-C_n)^\top$ gives $\relF(A^\beta,\widehat A^\beta)\le2\nrm{Q-C_n}_2$, and $n=(L-1)/2$.
\end{proof}

\begin{proof}[Proof of Proposition~\ref{prop:depthcount}]
For fixed $T$ and architecture, $(u_1,\dots,u_\Gamma,\lambda)\mapsto TC\diag(\lambda)C^\top T^\top$ is a smooth map from a manifold of dimension $6\Gamma+N$ into the $N(N+1)/2$-dimensional space of symmetric matrices. If $6\Gamma+N<N(N+1)/2$, every point is critical, and the image has Lebesgue measure zero by Sard's theorem, as has the union over the finitely many transforms. Covering a set of positive measure therefore requires $6\Gamma\ge N(N+1)/2-N$, that is, $\Gamma\ge N(N-1)/12$. Since a layer has at most $d/2$ gates, $L\ge N(N-1)/(6d)$. A symmetric $\widehat A=D\widehat SD^{-1}$ in eigen form satisfies $D^2\widehat S=\widehat SD^2$, so $D$ commutes with $\widehat S$ and $\widehat A=\widehat S$, which shows that $D=I$ may be assumed.
\end{proof}

\begin{proof}[Proof of Corollary~\ref{cor:spiked}]
$Q=TC$ is orthogonal with $Qe_{a_j}=v_j$. Proposition~\ref{prop:closure}(ii) applies to $f(\omega)=f(\sigma^2)\one+\sum_j(f(\sigma^2+\theta_j)-f(\sigma^2))e_{a_j}$, whose logarithm of the absolute value is a constant plus $s$ spikes and has QTT rank at most $s+1$. For $T=I$, the orthonormality of the $v_j$ gives $f(\Sigma)=f(\sigma^2)I+\sum_j\varphi_jv_jv_j^\top$ with $\varphi_j=f(\sigma^2+\theta_j)-f(\sigma^2)$ (cf.~\cite{beckermann2018} for general low-rank updates), and $r_q(v_jv_j^\top)=r_q(v_j)^2\le4^{\min(m_q,q,d-q)}$ by Lemma~\ref{lem:ent}.
\end{proof}

%% file: app_setup.tex
\section{Settings and Experimental Details}
\label{app:setup}

\subsection{Test operators}
CD1 is $\mathrm{tridiag}(-1-\alpha,2+c,-1+\alpha)$ with $\alpha=\mathrm{Pe}/(N+1)$, $\mathrm{Pe}=4$ and $c=0.02$. It satisfies $A=DSD^{-1}$ with $D=\diag(\varrho^k)$, $\varrho=\sqrt{(1+\alpha)/(1-\alpha)}$ and $S=\Phi\diag(\mu)\Phi$, where $\Phi$ is the orthonormal DST-I and $\mu_k=2+c-2\sqrt{1-\alpha^2}\cos(k\pi/(N+1))$. Its similarity has $\kappa_2(D)=54.17$ at $N=1024$ and $54.59$ at $N=65536$. CD2 is $H_1\otimes I+I\otimes H_2$ with operators of CD1 type of size $n=2^{d/2}$, $\alpha=\mathrm{Pe}/(n+1)$, $(\mathrm{Pe},c)=(4,0.02)$ for $H_1$ and $(2,0.05)$ for $H_2$, and $\kappa_2(D)=286.36$ at $N=1024$. CI is the symmetric circulant with $c_j=\exp(-\dist(j,0)^2/(2\ell^2))+0.05\,\delta_{j0}$, $\ell=N/32$, and $\dist$ the periodic distance. TP is the symmetric Toeplitz matrix $\exp(-(i-j)^2/(2\ell^2))+0.05\,\delta_{ij}$ with $\ell=N/32$. VS is tridiagonal with diagonal $a_{i-1/2}+a_{i+1/2}+0.02$ and off-diagonal $-a_{i+1/2}$, where $a_{i+1/2}=1+a_0\sin(2\pi x_{i+1/2})$, $x_{i+1/2}=(i+\frac12)/(N+1)$ and $a_0=0.3$. RD is $I+0.5G/\sqrt N$ with a standard Gaussian $G$.

In F1, $C_U$ is a random depth-$3$ brick-wall circuit of Cayley gates (scale $0.6$) and $C_V=C_UR$ with one further layer $R$ of gates with eigen-angles of at most $60^\circ$. The spectrum is $\log\sigma_j=\sum_ka_k(j_k-\frac12)$ with $a_k\sim U[-0.3,0.3]$ and two spikes $\sigma_j\leftarrow(1+\theta_j)\sigma_j$, $\theta_j\sim U[20,60]$, normalized to $\max_j\sigma_j=1$. P2m, P2w and P2 have depths $4$, $5$ and $7$, and SC$L$ is $C\diag(\sigma)C^\top$ with the F1 spectrum and a circuit of depth $L$. The Heisenberg chains are $\sum_i(X_iX_{i+1}+Y_iY_{i+1}+Z_iZ_{i+1})+\sum_ih_iZ_i$ on an open chain of $d=8$ spins with $h_i\sim U[-W,W]$, $W\in\{4,8\}$, shifted to $\lmin=1$. The four positive definite families are Gaussian kernels at random points with two length scales (KER-s, KER-w), a weighted grid-graph Laplacian (GL2) and a Jacobi matrix with random diagonal (AR), all at $N=256$. In Fig.~\ref{fig:storage}(a), one random circuit per depth $L\in\{1,\dots,6,8\}$ is used with $d=10$ and per-bit eigenvalues $\lambda_{k,i}\sim U[0.5,2]$. In Fig.~\ref{fig:tradeoffs}, $\sigma^2=0.5$, the two spikes have $\theta_j/\sigma^2\sim U[10,50]$, and the smooth bulk is $\lambda_i=\sigma^2(1+\sigma_\nu\sum_kw_k(1-2i_k))$ with $\nrm w_2=1$. For the depth panels, $\Sigma=0.5I+15vv^\top$ at $N=2^{10}$, and for each $L$ the off-diagonal norm $\nrm{\offdiag(C^\top\Sigma C)}$ was minimized by L-BFGS from several starts.

\subsection{Settings of Algorithm~\ref{alg:build}}
Table~\ref{tab:alg2settings} lists the settings used in all constructions. They were fixed on development seeds before the held-out runs. The spiked-covariance runs of Section~\ref{sec:scope-spiked} also tested whether $A$ is banded or Toeplitz before trying the transform dictionary.

\begin{table*}[!t]
\centering\scriptsize
\caption{Settings of Algorithm~\ref{alg:build}. $\eta_{\rm vp}$ is the variable-projection residual, $\hat s$ the number of detected spikes, $\theta_s$, $u_s$ and $v_s$ the Ritz approximations of their singular values and singular vectors, $\hat\beta$ the estimated bulk level and $\mu_1$ the largest Ritz value of $S^\top S$.}
\label{tab:alg2settings}
\input{tables/alg2_settings}
\end{table*}

\subsection{Seeds, software and timing}
CD1, CD2, CI, TP and VS are deterministic, and the seeds drive random matrices, sketches and starts. Development seed $100$ was used for Table~\ref{tab:functions}, SC3 and SC4 at $N=1024$, FC, Fig.~\ref{fig:storage}(b) and the CD1 runs of Experiment~2. Held-out seeds were used for SC3 at $N=4096$ ($0$--$2$) and $N=8192$ ($0$) and for Section~\ref{sec:num-cert} ($0$--$9$, and $0$--$4$ for P2 and the application operators). The Schur complement used seeds $0$ and $1$, and nothing was tuned on it. Test vectors are $8$ Gaussian columns from NumPy's \texttt{default\_rng(7)}, and the certificate sketch comes from an independent stream. The software was Python 3.11.9, NumPy 1.26.4 with OpenBLAS, SciPy 1.13.1 and Numba 0.60.0 on a shared laptop with an Intel Core i7-1365U and $31.6$ GiB of memory under Windows 11, CPU only. Times are wall-clock with the BLAS thread count set to one before NumPy was loaded, except for the scripts behind Table~\ref{tab:functions}, SC3 and SC4 at $N=1024$, the certificate ratios and the Heisenberg chains, whose thread count was not recorded. For CD1 at $N=65536$, nine constructions with the same code path and seed gave rank $9$ ($16.9$ KiB) in $63.5$--$147.4$~s or rank $24$ ($74.5$ KiB) in $122.9$--$189.5$~s. The tolerance $\max(10^{-15},10\,\eta_{\rm vp})$ lies below the rounding level of re-forming $e^g$ in double precision, so rounding decides between the exact rank $9$ and the cap $24$.

\subsection{Baselines of Experiment~2}
For CD1 (Table~\ref{tab:e01cost}), the baselines are the detected $T$ and $D$ with the dense eigenvalue vector from one product, a Zolotarev-type rational approximation of $x^{-1/2}$ with real positive shifts and tridiagonal solves ($A^{1/2}X=A(A^{-1/2}X)$), Chebyshev expansions with products only, extended Krylov iterations with tridiagonal solves, and banded solves for $A^{-1}$. The numbers of poles and the degrees are the smallest that reach errors of at most $10^{-12}$ on the same vectors, with the spectral interval from the closed form. For SC3, CG with per-column stopping and MINRES use the largest tolerance in $10^{-8},\dots,10^{-16}$ whose error is at most $10^{-12}$, Lanczos with full reorthogonalization uses the smallest dimension $m\le600$ that reaches $10^{-12}$, and the dense eigendecomposition forms $A$ from $N$ products. For the Schur complement, the two subdomain matrices (five-point stencil, $32$ interior rows of $N$ points, zero Dirichlet data) were factorized once by SuperLU, and a product solves both subdomains and subtracts the interface traces. The Lanczos baseline stops at the first dimension at which all three functions reach $10^{-12}$ against the closed-form reference, an oracle stop that favors it. Its protocol, with four predictions, and its script were frozen with SHA-256 hashes before the runs. The registered size $N=2^{14}$ was not run, as the registered time rule required.

\subsection{Experiment~3}
The four accepted SC3 representations of Experiment~2 were reused without refitting, and their construction times and product counts are those recorded at construction. Errors are column maxima over $8$ Gaussian vectors against $Cf(\sigma)C^\top X$ from the planted factors. Krylov dimensions are the smallest $m\le600$ with error at most $10^{-12}$, checked after every step up to $60$ and every $5$ steps afterwards with the skipped steps re-checked. K1 uses one run per function, K2 one run of dimension $\max_fm_f$ with full reorthogonalization, and K3 one run without reorthogonalization at the smallest dimension at which all functions reach $10^{-12}$. STeLLAR computes the weights $f(\zeta\odot e^{g})$ for all fourteen functions, and the dense baseline forms $A$ from $N$ products and calls \texttt{numpy.linalg.eigh}. The protocol, with functions, methods, targets and four predictions, was frozen before the runs. The timings of the registered run varied by up to a factor of $2.6$ between identical operations, partly because it ran on battery power. A deviation recorded after two of the four instances therefore made products and flops the primary comparison. The times in Fig.~\ref{fig:reuse} come from a later post hoc re-timing on mains power with an efficient Krylov evaluation (medians of $15$ interleaved rounds). The two ends of each break-even range in Fig.~\ref{fig:reuse}(c) use the recorded construction time and that time scaled by the slowdown $\rho=2.5$--$9.0$ of the product between the construction session and the timing session.

\subsection{Experiment~4}
The exact representations are SC with a random depth-$3$ circuit of Haar gates in $SO(4)$ (seeds $0$ and $1$) and $\log\sigma_i=\sum_ka_k(i_k-\frac12)$, $a_k\sim U[-a,a]$, two spikes, $a\in\{0.3,1,2\}$, and CD1 with $c\in\{2\times10^{-2},2\times10^{-4},2\times10^{-6}\}$, the DST-I and $C=I$. The log-spectrum and, for comparison, the spectrum were compressed by the TT-SVD at relative tolerance $10^{-14}$, with ranks $4$--$5$ (SC) and $9$--$18$ (CD1) for the log form and $3$--$4$ for the linear form. The measured gate errors were $\mu\le5.6\times10^{-8}$ in single and $\le5.8\times10^{-16}$ in double precision, and the measured transform errors were $\varepsilon_T=1.1$--$2.5\times10^{-7}$ in single precision. The protocol was frozen with its SHA-256 hash before the runs.

%% file: tables/alg2_settings.tex
\begin{tabularx}{\linewidth}{@{}>{\raggedright\arraybackslash}p{3.1cm}>{\raggedright\arraybackslash}X@{}}
\toprule
step & setting\\
\midrule
sketches & training sketch $k=32$ Gaussian columns, drawn in the transformed coordinates; certificate sketch $k'=32$ from an independent stream; acceptance $\eta_{\rm tr}<\tau=10^{-11}$\\
symmetry test & $\nrm{AX-A^\top X}_F/\nrm{AX}_F<10^{-14}$ on $4$ Gaussian columns\\
similarity $D$ & $\log M$ affine in the bits ($d$ parameters, start $0$); Levenberg--Marquardt (MINPACK, tolerances $10^{-15}$) on the scale-invariant residual of $MAX-A^\top MX$, $4$ Gaussian probes; $D=M^{-1/2}$ used iff the residual is ${<}10^{-10}$\\
transform & $\chi(T)$ from one block of $32$ products; candidates: identity, DST-I, DCT-II, Hartley on all bits or on the two halves; $T$ replaces $I$ iff $\chi(T)\le\chi(I)/2$; $T$ exact iff $\chi(T)<10^{-10}$\\
start & identity start iff the sketched relative off-diagonal part of $T^\top ST$ at identity gates is ${<}3\times10^{-2}$; otherwise block Lanczos on $S^\top S$ in the coordinates of $T$ (block size $2^{\lfloor d/2\rfloor}+1$, at most $60$ blocks, stopped when the spike count is stable and the Ritz residuals are ${\le}10^{-8}\mu_1$; bulk level from $16$ Rademacher probes; spike iff $\theta/\hat\beta>10$) and $32$ random brick-wall starts (Cayley scale $0.3$; if no spike is detected, $9$ random starts narrowed by successive halving), fitted for $400$ iterations to a loss that aligns circuit columns with the spike singular vectors; the best ones are refined on the sketch of $A_c=S-\sum_s(\theta_s-c_s)u_sv_s^\top$, $c_s=\hat\beta(\theta_s/\hat\beta)^{1/2}$, with the loss $\Delta_\nu=\sum_i\log(1+\kappa_i/\nu)$, $\kappa_i$ the sketched off-diagonal energy of row $i$, $\nu\propto\hat\beta^2$\\
gates & Riemannian preconditioned L-BFGS on $SO(4)$, retraction $u\exp(X)$, memory $250$, Armijo constant $10^{-4}$ with step halving; stop at residual ${\le}10^{-13}$, relative decrease ${\le}10^{-3}$ over $20$ iterations, or gradient norm ${<}10^{-14}$; at most $3000$ (variable projection) and $150$ (joint refinement) iterations\\
log-spectrum & TT-SVD of $\log|\delta|$ (signs give $\zeta$; $|\delta|$ clipped at $10^{-12}\max|\delta|$) at the smallest rank with relative error of the re-exponentiated $|\delta|$ ${\le}\max(10^{-15},10\,\eta_{\rm vp})$, at least $\hat s+2$, at most $24$; refinement ${\le}1000$ iterations; rank doubled (up to $24$) while the residual exceeds $\max(10^{-13},1.5\,\eta_{\rm vp})$\\
depths and restarts & every hypothesis once at depth $4$; if none is accepted, the best one at depth $4$ with up to $2$ restarts (new starts, same sketch), then depths $6$ and $8$; stop when accepted, after an identity start, or when deepening reduces $\eta_{\rm tr}$ by less than $10\%$\\
transform look-ahead & spike vectors of the block Krylov stage analyzed in each candidate basis; the least entangled transform is added as a hypothesis with circuits if its score is ${<}0.9$ times that of the identity, and fitted before the identity if ${<}0.5$ times\\
signs and relabeling & $|\delta|$ clipped at $10^{-12}\max|\delta|$ before the logarithm; $\zeta=\operatorname{sign}\delta$; a signed permutation of the four states of each first-layer pair and a Kronecker-product sign pattern are moved into the first-layer gates (for odd $d$, a sign factor on the last bit into a second-layer gate); alternating maximization, $10$ sweeps\\
bit order & entanglement score (sum of the von Neumann entropies over the $d-1$ contiguous cuts) of the $8$ leading singular vectors; local search by transpositions and segment reversals from the identity and $6$ random orders (at most $50$ rounds); accepted iff the score is ${<}0.9$ times that of the identity; run only after all cheap hypotheses failed and only if no transform, no exact $T$ and no $D$ were found\\
first-layer orientation & for bit-permutation hypotheses, swaps of the two bits of each first-layer pair in the bit order: all $2^{n_e}$ patterns if $2^{n_e}\le16$ ($n_e$ pairs), otherwise greedy single flips\\
matrix-free path (CD1, CI at $N\ge2^{12}$; Schur complement) & $\nrm S_F^2$ estimated from $128$ Gaussian columns; identity start; depth $4$; no restarts\\
\bottomrule
\end{tabularx}